\documentclass[twocolumn,amsmath,showkeys]{aastex702}

\usepackage{booktabs}

\begin{document}

\title{Towards scalable CLEAN imaging: Benchmarking major- and minor-loop strategies}

\shorttitle{Benchmarking CLEAN imaging strategies}
\shortauthors{Mueller et al.}
\correspondingauthor{Hendrik Mueller}

\author{Hendrik Mueller}
\affiliation{National Radio Astronomy Observatory, P.O. Box O, Socorro, NM 87801, USA}
\email[show]{hmuller@nrao.edu}

\author{Keenan Fiedler}
\affiliation{National Radio Astronomy Observatory, P.O. Box O, Socorro, NM 87801, USA}
\email{kjfiedle@andrew.cmu.edu}

\author{Dillon Dong}
\affiliation{National Radio Astronomy Observatory, P.O. Box O, Socorro, NM 87801, USA}
\email{ddong@nrao.edu}

\author{Sanjay Bhatnagar}
\affiliation{National Radio Astronomy Observatory, P.O. Box O, Socorro, NM 87801, USA}
\email{sbhatnag@nrao.edu}

\author{Mingyu Hsieh}
\affiliation{National Radio Astronomy Observatory, P.O. Box O, Socorro, NM 87801, USA}
\email{mhsieh@nrao.edu}

\begin{abstract}
The data volumes and imaging demands of next-generation radio interferometers make scalability a central requirement for image reconstruction. Recent developments have improved CLEAN imaging through more flexible minor-loop representations and accelerated major-loop updates, but the interplay between these advances remains insufficiently explored. In this manuscript, we benchmark promising CLEAN-based methods, whose maturity and compatibility with established processing pipelines offer a practical route to improvements that can be deployed on short timescales. We systematically compare minor- and major-loop algorithms in combination, pairing H\"ogbom, a new straightforward neural-network-assisted method, Multiscale, Autocorr, and Asp-CLEAN with Cotton--Schwab and conjugate-gradient (CG) major-loop strategies. More sophisticated minor-loop methods generally improve convergence and reconstruction quality, but their additional computational cost can offset these gains. Accelerating the major loop with CG typically produces larger improvements without a substantial increase in computational cost. These benefits saturate as different combinations approach comparable reconstruction quality, limiting the additional value of combining CG with increasingly elaborate minor-loop methods. A moderately deep Multiscale minor loop coupled with CG therefore offers a promising balance between reconstruction quality and runtime for the VLA. Neural-network-assisted transformations from H\"ogbom models to multiscalar representations can provide a computationally inexpensive alternative, although their relative performance varies between datasets. Exploratory VLBI, spectral-line, and wideband comparisons examine how these findings extend to other data regimes. These results establish a baseline for broader algorithmic comparisons and identify major-loop acceleration as the most effective route towards scalable CLEAN imaging within the configurations tested.
\end{abstract}

\keywords{Radio interferometry --- Deconvolution --- Astronomy image processing --- Computational methods --- Convolutional neural networks}

\section{Introduction}

Radio-interferometric imaging reconstructs the sky brightness distribution from correlations between signals recorded by pairs of antennas. Under the assumptions of the van Cittert--Zernike theorem, these measurements, known as visibilities, sample the Fourier transform of the sky brightness distribution \citep{Thompson2017}. Their sparse and irregular sampling, together with measurement noise and instrumental effects, makes image reconstruction an ill-posed inverse problem. Practical imaging algorithms must therefore combine an accurate description of the interferometer response with assumptions about the spatial and spectral structure of the sky, while keeping the computational cost manageable.

This balance becomes increasingly consequential for the next generation of instruments. The Square Kilometre Array \citep[SKA][]{Dewdney2009}, the next-generation Very Large Array \citep[ngVLA][]{Murphy2018, Selina2018}, and the DSA-2000 \citep{Hallinan2019}, together with the Wideband Sensitivity Upgrade of the Atacama Large Millimeter/submillimeter Array \citep[ALMA WSU;][]{Carpenter2022}, motivate imaging methods that can exploit improved sensitivity while processing substantially larger data volumes. For observatory pipelines, reconstruction quality must be considered alongside runtime, robustness, and the ability to support diverse observing modes with limited manual intervention. Scalability is consequently a central requirement in the design of these pipelines \citep{ngvla_comp_7, Kepley2023, Hunter2023, Bhatnagar2025}.

CLEAN \citep{Hogbom1974} remains a principal approach to meeting these requirements. Its commonly used Cotton-Schwab formulation separates reconstruction into two nested loops \citep{Schwab1984}. The major loop evaluates the current image model against the observed visibilities and forms an updated residual image. The minor loop uses this image to construct a model update through an approximate deconvolution. This separation concentrates repeated deconvolution steps in the image domain, where their cost does not directly depend on the number of visibilities, and reserves the more expensive visibility-domain operations for the major loop. It also provides a modular architecture in which the treatment of the measurement process and the reconstruction of image structure can be developed separately.

In the major loop, model visibilities are predicted using the interferometric measurement operator and subtracted from the observations; the corresponding weighted adjoint maps the residual visibilities back to the image domain. A variety of algorithms implement these operations while accounting for different effects in the interferometer response, including noncoplanar baselines, primary-beam attenuation and its time, frequency, and antenna dependence, beam rotation, instrumental polarization, and ionospheric effects \citep{Smirnov2011b}. These include $w$-projection \citep{Cornwell2008b} and $w$-stacking \citep{Offringa2014} for noncoplanar baselines, A-projection and AW-projection for direction-dependent antenna and propagation responses \citep{Bhatnagar2008, Tasse2013}, and wideband A-projection for the beam's frequency dependence \citep{Bhatnagar2013}. Direction-dependent faceting \citep{Tasse2018} and image-domain gridding \citep{vanderTol2018} provide alternative approaches.

The implementation of the measurement operator is distinct from the choice of how successive major-loop updates are constructed. As discussed by \citet{Bhatnagar2025, Bester2025, Mueller2026}, the residual calculation in the classical Cotton-Schwab cycle can be understood in terms of the gradient of the visibility-domain $\chi^2$ objective. Building on this interpretation, \citet{Mueller2026} proposed a major-loop update strategy based on conjugate search directions, with promising runtime improvements. This strategy is compatible with the measurement-operator implementations described above and offers a route to acceleration.

In the minor loop, the model update is obtained by approximately solving the normal equations as an image-domain deconvolution problem. In the optimization interpretation, this step approximates the action of an inverse Hessian \citep{Bhatnagar2025, Bester2025, Mueller2026}. The original H\"ogbom CLEAN uses matching pursuit: it locates a peak in the residual image, subtracts a scaled and shifted point-spread function, and adds the corresponding delta component to the model. Later variants use extended components and spectral representations to reconstruct emission across multiple spatial scales and frequencies \citep{Bhatnagar2004, Cornwell2008, Rau2011, Offringa2014, Offringa2017, Mueller2023a, Mueller2025, Hsieh2026, Ma2026}. These choices affect both the cost of individual model updates and the accuracy of the reconstruction. Because the major and minor loops jointly determine reconstruction quality and computational performance, we use ``CLEAN'' to denote their combination throughout this manuscript rather than just the deconvolution part.

Numerous alternatives to CLEAN have also been developed, including maximum-entropy methods \citep{Cornwell1985}, Bayesian methods \citep[e.g.][]{Junklewitz2016, Broderick2020b, Tiede2026}, compressive-sensing approaches \citep[e.g.][]{Starck1994, Wiaux2009, Garsden2015, Onose2017, Mueller2022, Mueller2023b}, regularized maximum-likelihood methods \citep[e.g.][]{Akiyama2017, Chael2018, Mueller2023c, Mus2024c}, and approaches based on machine learning \citep[e.g.][]{Connor2022, Sun2022, Aghabiglou2024}. These methods introduce different image representations, priors, and optimization strategies to address limitations of CLEAN. Comparisons have demonstrated impressive improvements in resolution, dynamic range and interpretability in many settings \citep[e.g.][]{Arras2021, Dabbech2024}, while other comparisons have still found CLEAN variants to be competitive \citep{Offringa2017, Bester2025}. In practice, however, especially at observatory-wide pipeline deployments, CLEAN has remained the standard until now.

For routine pipeline processing, CLEAN's computational efficiency and integration into calibration and imaging workflows remain substantial advantages, and its reconstruction quality is likely to remain sufficient for most science cases \citep{Kepley2023, Bester2025}. Multiscale variants continue to be developed within observatory software \citep{CASA2022, Hunter2023, Bhatnagar2025}, with large surveys and mosaics placing particular demands on their computational performance \citep{Kepley2023}. 

While CLEAN remains the standard algorithm at the observatory level, it has also seen a range of recent developments within that framework that have improved CLEAN's capabilities \citep[e.g. in the last decade][]{Zhang2016, Offringa2017, Zhang2018, Zhang2020, CASA2022, Zhang2023, Mueller2023a, Jarret2024, Mueller2025, Bhatnagar2025, Mueller2026, Hsieh2026, Ma2026}. The modular major–minor-loop architecture offers several opportunities for improvement in either the major loop or the minor loop, but the performance of each component must be assessed in combination with the other rather than alone. Recently proposed improvements to the minor loop algorithm affect the convergence speed in the major loop. Conversely, changes to the major-loop strategy also affect the performance of the minor loop. This motivates a systematic comparison of their individual contributions and interactions.

In this work, we investigate how the choice of the most common and most promising major- and minor-loop algorithms affects CLEAN's performance and scalability. We compare ten combinations formed from two major-loop strategies, Cotton-Schwab \citep{Schwab1984} and the conjugate-gradient-based strategy of \citet{Mueller2026}, and five minor-loop methods: H\"ogbom CLEAN \citep{Hogbom1974}, multiscale CLEAN \citep{Cornwell2008}, Asp-CLEAN \citep{Bhatnagar2004}, a new straightforward neural-network-based approach, and Autocorr-CLEAN \citep{Mueller2025}. While these methods have shown promising improvements in isolation, i.e. by accelerating either the major loop or the minor loop, we study their combination here for the first time, e.g. whether the respective improvements multiply, or the performance saturates.

Our focus on CLEAN methods only is intentional and motivated by two priorities. First, observatories need scalable algorithms that can be deployed on short timescales. CLEAN and its established multiscale variants provide a mature, extensively tested foundation; improvements that preserve this architecture can build on existing implementations and validation, shortening the path to deployment. Alternative imaging algorithms may offer substantial benefits, but achieving comparable readiness across observing modes and source structures requires further development, validation, integration into automated workflows, and likely years of experience in practice. Second, evaluating these alternative imaging algorithms also requires a competitive baseline, currently lacking, that establishes the accuracy and runtime achievable with modern CLEAN variants. We therefore first investigate the performance ceiling of the established CLEAN approach to establish the standard against which novel algorithms should be compared (rather than competing against simple H\"ogbom CLEAN).

The present study uses narrowband data to identify promising major- and minor-loop combinations. Supplementary examples illustrate the extension of major-loop acceleration to spectral cubes and wideband continuum imaging. Once this baseline benchmark is established, subsequent works will extend the full algorithm comparison to wideband data and compare non-CLEAN approaches against the established benchmark.

\section{Theory}
\label{sec:theory}

\subsection{Radio-interferometric imaging}
\label{sec:measurement}

A radio interferometer measures correlations between the electric fields received by pairs of antennas. In the narrowband approximation, these complex visibilities are related to the sky brightness through the radio-interferometric measurement equation \citep{Smirnov2011, Thompson2017}. For antennas $p$ and $q$, its full-polarization form can be written as
\begin{align} \nonumber
    & \mathbf{V}_{pq}(t,\nu)
    = \\
    & \int_{\Omega}
    \mathbf{J}_{p}(\boldsymbol{s},t,\nu)\,
    \mathbf{S}(\boldsymbol{s},\nu)\,
    \mathbf{J}_{q}^{\dagger}(\boldsymbol{s},t,\nu)\,
    e^{-2\pi i\boldsymbol{u}_{pq}(t,\nu)\cdot
    (\boldsymbol{s}-\boldsymbol{s}_{0})}
    \,\mathrm{d}\Omega \nonumber\\
    & {}+ \mathbf{N}_{pq}.
    \label{eq:rime}
\end{align}
Here, $\mathbf{S}$ is the sky brightness coherency matrix, $\mathbf{J}_{p}$ describes the instrumental and propagation response associated with antenna $p$, $\boldsymbol{u}_{pq}$ is the baseline vector in wavelengths, and $\boldsymbol{s}_{0}$ is the phase-reference direction. The dagger denotes the Hermitian transpose, and $\mathbf{N}_{pq}$ represents measurement noise. The Jones matrices may contain both direction-independent gains and direction-dependent responses, including primary-beam and ionospheric effects.

For scalar imaging, after calibration and with the instrumental response temporarily omitted, Eq.~\eqref{eq:rime} reduces to
\begin{align} \nonumber
    & V(u,v,w)
    =
    \int
    \frac{I(l,m)}{n}
    e^{-2\pi i[ul+vm+w(n-1)]}
    \,\mathrm{d}l\,\mathrm{d}m,
    \\
    & n=\sqrt{1-l^{2}-m^{2}},
    \label{eq:scalar_rime}
\end{align}
where $(l,m,n)$ are direction cosines. For a sufficiently small field, $n\simeq1$ and the $w$-dependent phase can be neglected, yielding the familiar two-dimensional Fourier relation.

After discretization, we write the imaging problem as
\begin{equation}
    \boldsymbol{v}
    =
    \Phi\boldsymbol{x}
    +
    \boldsymbol{\epsilon},
    \label{eq:discrete_measurement}
\end{equation}
where $\boldsymbol{x}$ is the image model, $\boldsymbol{v}$ contains the observed visibilities, and $\Phi$ includes the adopted instrumental response and sampling. We consider imaging with fixed calibration solutions, so that $\Phi$ is linear. Its numerical evaluation typically involves Fourier transformation and degridding, with additional operations for direction-dependent effects.

For a fixed visibility-weight matrix $W$, the data-fidelity objective is
\begin{equation}
    \chi^2(\boldsymbol{x})
    =
    \frac{1}{2}
    \left\|
    W^{1/2}
    (\boldsymbol{v}-\Phi\boldsymbol{x})
    \right\|_{2}^{2}.
    \label{eq:data_fidelity}
\end{equation}
Inverse noise-variance weighting gives the usual least-squares likelihood for Gaussian noise; other imaging weights modify the relative contributions of the sampled spatial frequencies. For a real-valued image model, define
\begin{equation}
    \boldsymbol{b}
    =
    \operatorname{Re}(\Phi^{\dagger}W\boldsymbol{v}),
    \qquad
    H
    =
    \operatorname{Re}(\Phi^{\dagger}W\Phi).
    \label{eq:normal_operator}
\end{equation}
The residual image and gradient are then
\begin{equation}
    \boldsymbol{r}(\boldsymbol{x})
    =
    \boldsymbol{b}-H\boldsymbol{x}
    =
    -\nabla \chi^2(\boldsymbol{x}),
    \label{eq:residual_gradient}
\end{equation}
and $H$ is the Hessian of $\chi^2$. Incomplete sampling makes the normal equations,
$H\boldsymbol{x}=\boldsymbol{b}$, underdetermined or poorly conditioned, so data fidelity alone does not specify a unique, stable image.

The major--minor-loop architecture separates evaluation of this residual from the construction of an image update \citep{Schwab1984}. The major loop predicts model visibilities, subtracts them from the observations, and applies the weighted adjoint to form a new residual image. The minor loop approximately solves
\begin{equation}
    \widetilde{H}\boldsymbol{z}_{k}
    \simeq
    \boldsymbol{r}_{k},
    \label{eq:minor_problem}
\end{equation}
where $\widetilde{H}$ is an image-domain approximation to the normal operator. Under the shift-invariant approximation, $\widetilde{H}$ is convolution with a point-spread function $B$, and Eq.~\eqref{eq:minor_problem} becomes a deconvolution problem. Direction-dependent responses (such as primary beams) generally break exact shift invariance; the major loop accounts for the response retained in $\Phi$ when the residual is recomputed.

We denote the minor-loop operation by
\begin{equation}
    \boldsymbol{z}_{k}
    =
    \mathcal{D}(\boldsymbol{r}_{k};\widetilde{H}).
    \label{eq:minor_mapping}
\end{equation}
The mapping $\mathcal{D}$ includes the component representation, selection rules, masks, gains, and stopping criteria. It therefore supplies both an approximate solution of the normal equations and implicit regularization. The correspondence between minor-loop deconvolution and approximate Hessian inversion is useful for constructing algorithms, but does not make CLEAN exactly equivalent to unconstrained Newton minimization \citep{Bhatnagar2025, Bester2025, Mueller2026}.

\subsection{Major-loop update strategies}
\label{sec:major_strategies}

We distinguish the numerical implementation of $\Phi$ from the strategy used to accumulate successive image updates. The Cotton--Schwab and conjugate-gradient-based strategies considered here use the same basic operations of visibility prediction, residual imaging, and minor-loop deconvolution. They differ in how the resulting update directions are combined.

In the Cotton--Schwab (CS) scheme, the minor-loop model is added directly to the accumulated image:
\begin{align}
    \boldsymbol{z}_{k}
    &=
    \mathcal{D}(\boldsymbol{r}_{k};\widetilde{H}),\\
    \boldsymbol{x}_{k+1}
    &=
    \boldsymbol{x}_{k}+\boldsymbol{z}_{k},\\
    \boldsymbol{r}_{k+1}
    &=
    \operatorname{Re}
    \left[
    \Phi^{\dagger}W
    (\boldsymbol{v}-\Phi\boldsymbol{x}_{k+1})
    \right].
    \label{eq:cs_update}
\end{align}
The minor-loop gain is already included in $\boldsymbol{z}_{k}$. Periodic visibility-domain subtraction corrects errors accumulated while deconvolving with the approximate image-domain operator \citep{Schwab1984}. This permits many relatively inexpensive image updates between evaluations of the full measurement response.

The conjugate-gradient-based strategy of \citet{Mueller2026} additionally retains information from the preceding search direction. It is motivated by preconditioned conjugate gradients, with the minor loop supplying an approximate inverse Hessian operation. Starting with $\boldsymbol{p}_{0}=\boldsymbol{z}_{0}$, the model is updated according to
\begin{align}
    \alpha_{k}
    &=
    \frac{
    \langle\boldsymbol{r}_{k},\boldsymbol{p}_{k}\rangle
    }{
    \langle\boldsymbol{p}_{k},
    \widetilde{H}\boldsymbol{p}_{k}\rangle
    },\\
    \boldsymbol{x}_{k+1}
    &=
    \boldsymbol{x}_{k}
    +
    \alpha_{k}\boldsymbol{p}_{k}.
    \label{eq:cg_model}
\end{align}
After recomputing the residual through the major loop, a new minor-loop update is obtained and combined with the previous direction:
\begin{align}
    \boldsymbol{z}_{k+1}
    &=
    \mathcal{D}(\boldsymbol{r}_{k+1};\widetilde{H}),\\
    \beta_{k}
    &=
    -
    \frac{
    \langle\boldsymbol{z}_{k+1},
    \widetilde{H}\boldsymbol{p}_{k}\rangle
    }{
    \langle\boldsymbol{p}_{k},
    \widetilde{H}\boldsymbol{p}_{k}\rangle
    },\\
    \boldsymbol{p}_{k+1}
    &=
    \boldsymbol{z}_{k+1}
    +
    \beta_{k}\boldsymbol{p}_{k}.
    \label{eq:cg_direction}
\end{align}
Here, $\langle\cdot,\cdot\rangle$ is the image-domain inner product. The coefficient $\beta_k$ makes consecutive search directions conjugate with respect to $\widetilde{H}$. When $\widetilde{H}=H$, $\alpha_k$ minimizes the quadratic objective along $\boldsymbol{p}_k$.

In practical imaging, approximate deconvolution, stopping criteria, and differences between $\widetilde{H}$ and $H$ prevent a general identification with exact linear conjugate gradients. Conjugacy with all earlier directions is consequently approximate, and restarting may be useful \citep{Mueller2026}. Nevertheless, retaining a previous direction can reduce repeated corrections of already modeled structure and accelerate convergence across major loops. The additional cost consists of image operations, inner products, and application of the approximate normal operator. This cost is usually negligible compared to the cost of gridding in the residual update \citep{Mueller2026}.

\subsection{Minor-loop algorithms}
\label{sec:minor_algorithms}

We consider five minor-loop CLEAN deconvolution techniques, including established publicly available variants supported by major radio astronomy software such as CASA \citep{CASA2022} and promising new approaches. These five minor-loop methods differ primarily in their representation of emission and in how they construct model updates from the residual. These choices determine the work required per iteration, the number of iterations needed, and the structures that can be represented efficiently. We describe their defining principles below and summarize their differences in Table~\ref{tab:minor_loop_comparison}; implementation choices and control parameters are specified with the benchmark setup.

\subsubsection{H\"ogbom CLEAN}
\label{sec:hogbom}

H\"ogbom CLEAN represents the image as a sum of point components \citep{Hogbom1974}. At minor iteration $j$, it identifies the largest absolute residual within the allowed support,
\begin{equation}
    \boldsymbol{\ell}_{j}
    =
    \operatorname*{arg\,max}_{\boldsymbol{\ell}}
    |\rho_j(\boldsymbol{\ell})|,
\end{equation}
where $\rho_j$ is the current minor-loop residual. For a PSF normalized to unit peak and a loop gain $g$, the component amplitude is
$a_j=g\,\rho_j(\boldsymbol{\ell}_j)$. The updates are
\begin{align}
    z_{j+1}(\boldsymbol{\ell})
    &=
    z_j(\boldsymbol{\ell})
    +
    a_j\delta(\boldsymbol{\ell}-\boldsymbol{\ell}_j),\\
    \rho_{j+1}(\boldsymbol{\ell})
    &=
    \rho_j(\boldsymbol{\ell})
    -
    a_jB(\boldsymbol{\ell}-\boldsymbol{\ell}_j).
\end{align}
Each iteration requires a peak search and a scaled PSF subtraction (rather than a full convolution). This simplicity makes individual iterations inexpensive, but extended emission may require many point components and repeated corrections.

\subsubsection{Multiscale CLEAN}
\label{sec:multiscale}

Multiscale CLEAN generalizes this representation to a prescribed collection of spatial templates, including a point-source scale \citep{Cornwell2008}. The model takes the form
\begin{equation}
    z(\boldsymbol{\ell})
    =
    \sum_j
    a_j K_{s_j}(\boldsymbol{\ell}-\boldsymbol{\ell}_j),
    \label{eq:multiscale_model}
\end{equation}
where $K_s$ is a template of spatial scale $s$, typically a Gaussian or a spheroidal function. The residual is correlated with each template, and the algorithm selects a position and scale using the resulting peaks, together with a scale-dependent bias. A scaled template is added to the model, and its PSF response is subtracted from the residual.

The template--PSF products and cross terms between scales can be precomputed, allowing all scale-dependent residuals to be updated by shifting, scaling, and subtraction. Compared with H\"ogbom CLEAN, each iteration processes additional scale channels, but a single extended component can replace many point components. The method trades this extra work and storage for faster and more accurate representation of extended emission. Its performance depends on the selected scales and their relative bias.

\subsubsection{Asp-CLEAN}
\label{sec:asp}

Asp-CLEAN extends the multiscale approach by optimizing the spatial scale of each selected component \citep{Bhatnagar2004,Hsieh2021}. It uses the same model representation as Eq.~\ref{eq:multiscale_model}, typically with Gaussian templates $K_s$. The essential difference is that $s_j$ is a fitted parameter, rather than being restricted to a prescribed list of scales. Asp-CLEAN can therefore adapt a component's extent to the emission instead of approximating it through a combination of nearby fixed scales.

Each update begins with a multiscale search: the residual is smoothed with a set of trial templates, and the resulting peaks provide an initial component position, amplitude, and scale. This MS-CLEAN-like selection is followed by numerical optimization of the template component with respect to $s_j$, $a_j$, and $\mathbf{l}_j$. The optimized component is then added to the model with a loop gain, and its corresponding PSF response is subtracted from the residual, as in MS-CLEAN.

Thus, the initial scale list supplies starting estimates for the optimization rather than a fixed dictionary for the final reconstruction. This additional flexibility can represent emission with fewer components and reduce residual structure caused by a mismatch between the source and the available templates. It also introduces fitting work beyond the discrete scale search of MS-CLEAN. Asp-CLEAN therefore trades a potentially more efficient representation of the emission for a higher cost per component update.

\subsubsection{Neural-network-assisted CLEAN}
\label{sec:nn_clean}

We also include a novel approach assisted by a neural network (NN) that remains closely rooted in the established multiscalar CLEAN framework. This choice follows our aim of studying methods that could be deployed on short timescales and establishing a baseline for CLEAN-like algorithms. The network approximates the change of representation from a sparse H\"ogbom model to a multiscalar model. Below, we describe its objective, training, architecture, and integration into the imaging loop.

\paragraph{Objective.}
Multiscalar CLEAN variants can represent extended emission more accurately than H\"ogbom CLEAN, but require additional computations to identify and update components at different scales. Our objective is to bridge these approaches by learning a transformation from a H\"ogbom model, represented by point-source components, to a model composed of multiscalar components. We first run the relatively inexpensive H\"ogbom algorithm and then apply the network to transform its model. In this way, we aim to approach the reconstruction quality of multiscale methods while retaining much of the computational efficiency of point-source deconvolution.

This approach is motivated by the expectation that much of the source structure we seek to recover is already encoded in the H\"ogbom components. For example, clusters of components with similar amplitudes may collectively describe diffuse emission, whereas isolated components and sharp features may trace compact emission. The network is intended to recognize these patterns and replace clusters associated with extended emission with a more appropriate multiscale representation, while preserving compact features. The information needed for this transformation is therefore expected to be present in the component locations, amplitudes, and relative clustering. Starting from an existing data fit and a reasonable representation of the source, we restrict the learned task to refining that representation. This follows our focus on straightforward extensions to CLEAN: the network automates a familiar change of representation, in which multiscalar components describe diffuse emission more naturally than clusters of point sources. By narrowing the task in this way, we aim to reduce dependence on the training distribution compared with learning the entire reconstruction from the measurements, although training bias remains possible.

\begin{figure*}[t]
    \centering
    \includegraphics[width=\textwidth]{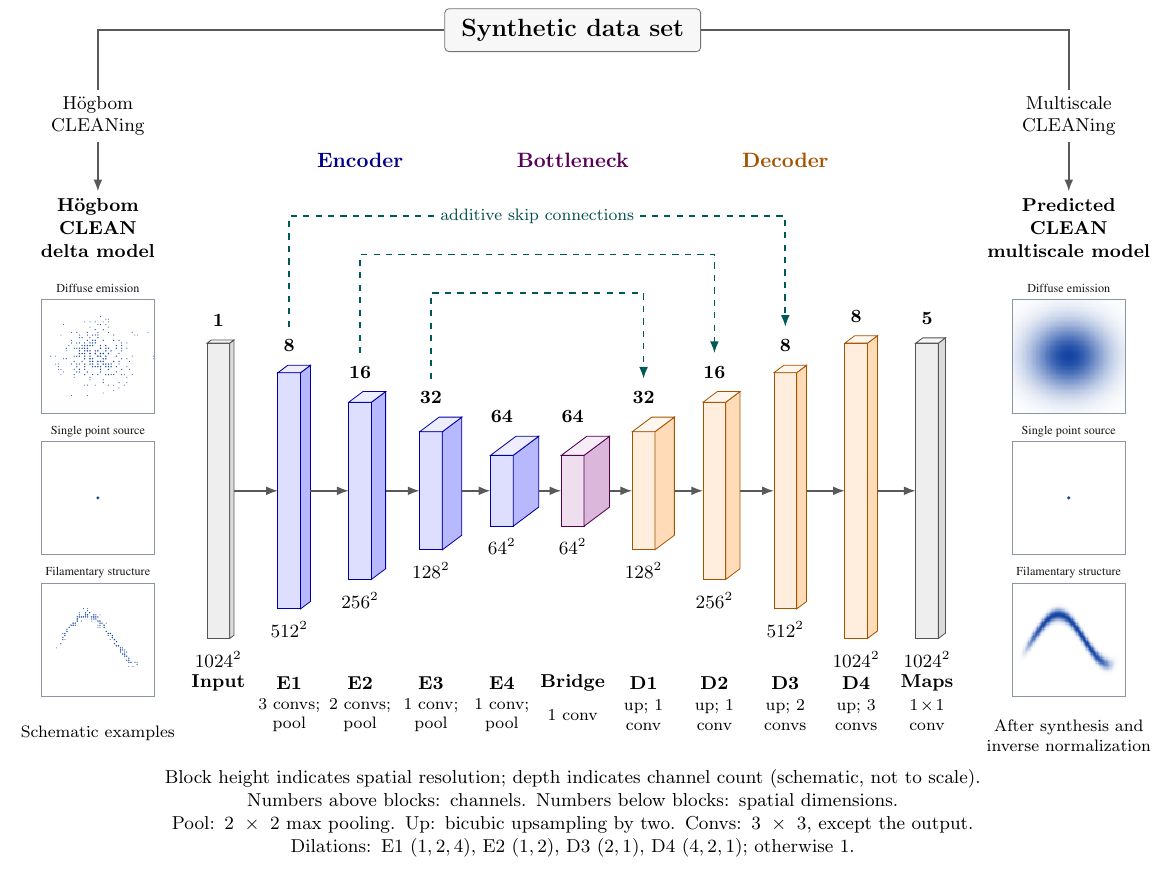}
    \caption{Encoder--decoder architecture of the NN-assisted minor loop. The upper branches show how the synthetic data set is CLEANed with H\"ogbom and Multiscale methods to generate paired training inputs and targets, respectively. Three matched schematic examples show diffuse emission (top), a single point source (middle), and filamentary structure (bottom), with the input H\"ogbom delta-component models on the left and predicted multiscale models after synthesis and inverse normalization on the right. Each row illustrates a separate input--output example; the point-source example remains compact. The network itself predicts five component maps, which are combined to form the model image. Block dimensions schematically indicate spatial resolution and channel count; encoder tensors are shown after pooling. Dashed arrows denote additive skip connections. The five output maps correspond to component widths of 0, 3, 5, 10, and 19 pixels on the network grid. Batch normalization, PReLU activations, and training-time dropout are omitted for clarity.}
    \label{fig:nn_architecture}
\end{figure*}

\paragraph{Training.}
Figure~\ref{fig:nn_architecture} illustrates the paired training procedure: H\"ogbom and Multiscale CLEAN are applied to the same simulated observations to construct the input delta-component models and target multiscale models, respectively.
During training, the network's internal weights are adjusted to reproduce the paired Multiscale CLEAN targets from the H\"ogbom input models. Validation examples are excluded from these weight updates and are used to assess performance on held-out pairs. The weights remain fixed when the trained network is subsequently applied during imaging. The original training set contains 500 paired H\"ogbom and Multiscale CLEAN representations of simulated VLA A-configuration observations. The input skies were obtained from ENZO simulations \citep{Gheller2022}, rescaled to the imaging field and resolution, and converted to measurement sets with CASA \texttt{simobserve}. The training script splits these pairs into 80\% training and 20\% validation data with a fixed random seed. It supports consistent rotations and reflections of each input, target, and mask. Normalization reduces the dynamic range of component amplitudes presented to the network, limiting the dominance of the brightest components during training. Input and output normalization are fitted separately using a signed logarithmic transformation followed by a Yeo--Johnson transformation \citep{YeoJohnson2000}, which can accommodate both positive and negative values.

\begin{figure}[t]
    \centering
    \includegraphics[width=\columnwidth]{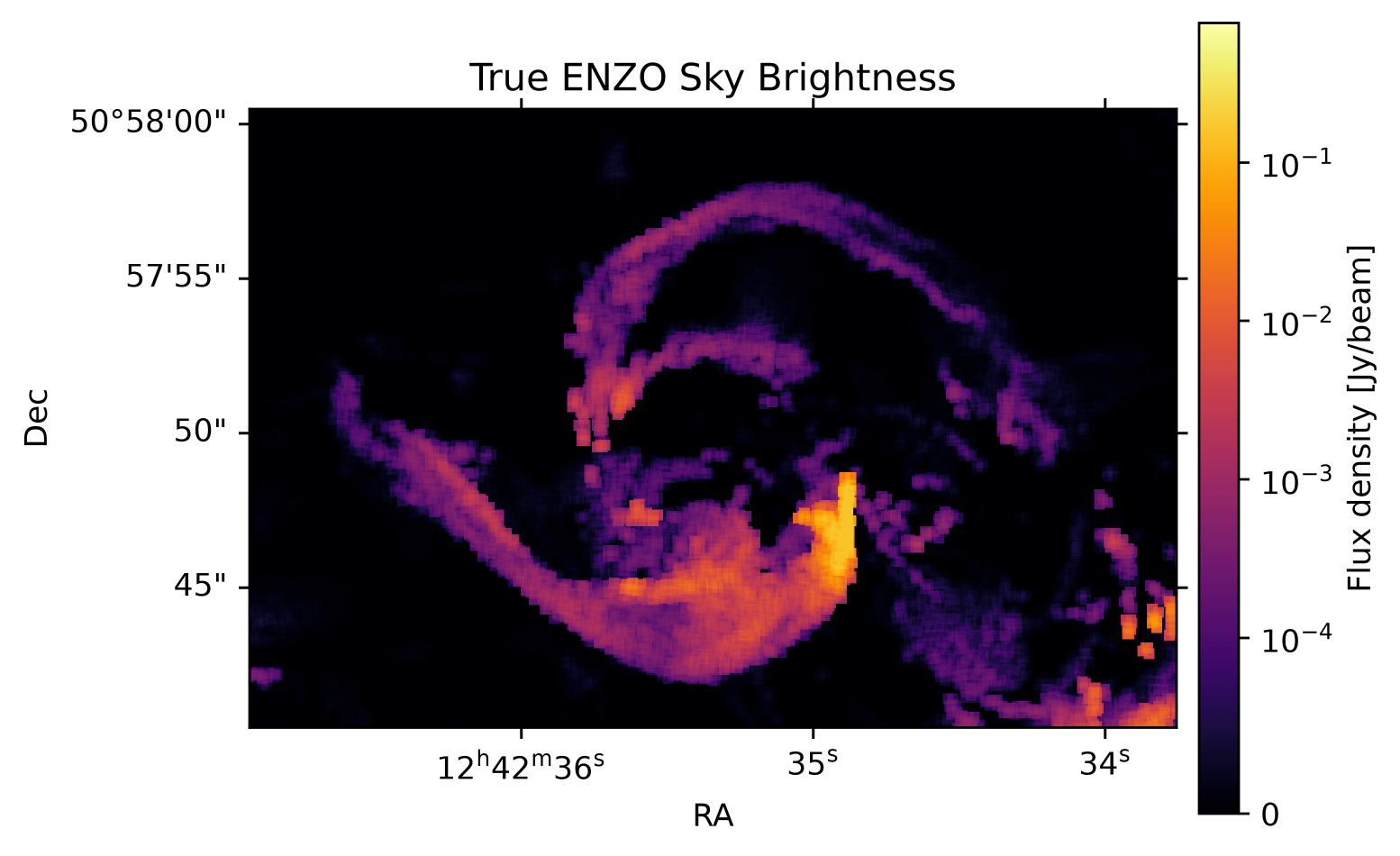}
    \caption{Example ENZO sky brightness distribution illustrating the source structure used to construct the NN training data. Compact bright features coexist with diffuse and filamentary emission. The network is supervised by CLEAN reconstructions of simulated observations of such skies, rather than by the input sky directly.}
    \label{fig:nn_training_sky}
\end{figure}

Let $h$ denote a H\"ogbom model, $T_{\rm in}$ and $T_{\rm out}$ the saved input and output normalization mappings, and $f_\theta$ the network with learned weights $\theta$. For an input flux scale $a>0$, the predicted component-amplitude map for spatial scale $s$, expressed in normalized coordinates, is $\widehat c_s=[f_\theta(T_{\rm in}(h/a))]_s$. These maps are combined with the spatial templates $K_s$ to obtain the synthesized model $\widehat u$ in normalized coordinates:
\begin{equation}
 \widehat u=u_0+\sum_s K_s*(\widehat c_s-u_0),
 \qquad u_0=T_{\rm out}(0),
 \label{eq:nn_synthesis}
\end{equation}
The inverse output transformation and restoration of the input flux scale then give the candidate model $z_{\rm NN}$ in physical units,
\begin{equation}
 z_{\rm NN}=a\,T_{\rm out}^{-1}(\widehat u).
 \label{eq:nn_inverse_synthesis}
\end{equation}
Here $a$ is the flux scale used to rescale the input model before normalization, with $a=1$ when no additional flux scaling is applied. Subtracting and restoring $u_0$ accounts for the nonzero normalized representation of empty pixels. This synthesis is performed before the nonlinear inverse transformation and should not be interpreted as a sum of independently denormalized component maps.

Training minimizes a scalar loss $\mathcal L$ that penalizes both the component-map error and the error of the synthesized model. Let $u_{\rm MS}$ denote the target Multiscale CLEAN model in normalized coordinates and $c_{\rm MS}$ its corresponding array of normalized component-amplitude maps. For the mean squared error $\mathrm{MSE}_M$ evaluated within a CLEAN mask $M$, the available implementation uses
\begin{equation}
 \mathcal L=30\,\mathrm{MSE}_M(\widehat u,u_{\rm MS})
 +20\,\mathrm{MSE}_M(\widehat c,c_{\rm MS}),
 \label{eq:nn_loss}
\end{equation}
The synthesized-model term measures agreement with the target model image, while the component-map term also constrains how emission is assigned to the individual spatial scales. The coefficients 30 and 20 set the relative weights of these two terms. One epoch corresponds to a complete pass through the training set. The accompanying loss archive records 200 epochs and both terms, with the optional channel-diversity penalty disabled. The training routine selects the checkpoint with the lowest validation loss. It specifies AdamW \citep{LoshchilovHutter2019}, an optimization algorithm that adapts the weight updates using gradient information and separately applies weight decay to discourage large weights. The learning rate sets the overall update scale, while the weight-decay coefficient controls the strength of this shrinkage. The specified learning rate and weight decay are both $0.01$, and the batch size is 32, meaning that each weight update uses a group of 32 training pairs.

\paragraph{Network architecture.}
The network is a convolutional encoder--decoder with additive skip connections, illustrated in Fig.~\ref{fig:nn_architecture}. The encoder progressively reduces the spatial resolution of the normalized H\"ogbom model while increasing the number of feature channels. The decoder restores the resolution through upsampling and convolution, combining these features with those passed through three skip connections. It predicts five component maps corresponding to the adopted spatial scales, which are combined and transformed back to physical units using Eqs.~\ref{eq:nn_synthesis} and \ref{eq:nn_inverse_synthesis}. The network operates on a $1024^2$ pixel grid, with resampling between the network and imaging grids, and its weights remain fixed during imaging.

\begin{figure*}[t]
    \centering
    \includegraphics[width=0.85\textwidth]{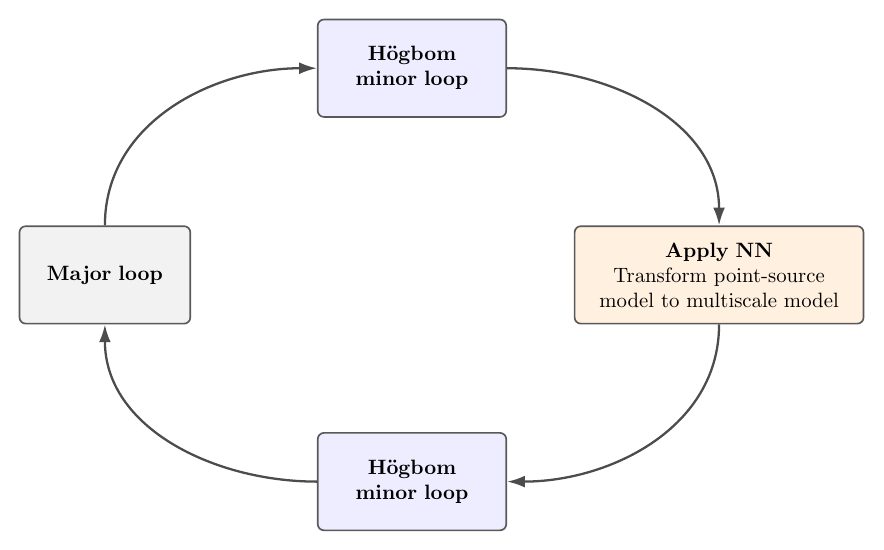}
    \caption{Schematic workflow of NN-assisted CLEAN. Clockwise arrows connect the major loop, an initial H\"ogbom minor loop, the NN transformation from a point-source model to a multiscale model, and a second H\"ogbom minor loop. The cycle repeats through the major loop. The NN proposal is subject to the residual-based acceptance checks described in the text.}
    \label{fig:nn_workflow}
\end{figure*}

\paragraph{Integration into the imaging loop.}
Figure~\ref{fig:nn_workflow} summarizes the iterative imaging workflow. Each hybrid minor-loop sequence begins with H\"ogbom deconvolution, applies the network to transform the resulting point-source model into a multiscale model, and finishes with a second H\"ogbom pass. The return arrow indicates that the sequence is repeated following the next major-loop update. The final pass corrects residual compact structure and other discrepancies left by the learned proposal. To match the H\"ogbom iteration budget used for comparison, we divide it equally between the two passes. For example, a budget of 100 iterations per cycle corresponds to 50 iterations before the network transformation and 50 afterwards.

The network output is treated as a candidate rather than accepted unconditionally. If $z_{\rm H}$ is the current H\"ogbom model and $z_{\rm NN}$ the candidate, define $d=B*(z_{\rm NN}-z_{\rm H})$, where $B$ is the minor-loop PSF and $\rho$ is the current residual image. Thus, $d$ is the predicted change in the model's PSF response. The driver chooses
\begin{equation}
 \lambda=\operatorname*{arg\,min}_{0\leq t\leq1}
 \lVert\rho-t d\rVert_2^2,
 \label{eq:nn_blend}
\end{equation}
subject also to a configured bound on the residual peak. The coefficient $\lambda$ determines how much of the proposed model change is accepted: $\lambda=0$ retains the H\"ogbom model, whereas $\lambda=1$ accepts the complete NN proposal. Intermediate values blend the two models. It applies $z_{\rm H}+\lambda(z_{\rm NN}-z_{\rm H})$ and the paired residual $\rho-\lambda d$, or retains the original pair if the proposal fails the checks. This image-domain safeguard checks the residual under the minor-loop PSF approximation; it does not guarantee improved recovery of the true sky. The subsequent major loop still evaluates the model against the visibilities. The same hybrid procedure can therefore supply updates to either CS or CG.

\begin{figure*}[t]
    \centering
    \includegraphics[width=\textwidth]{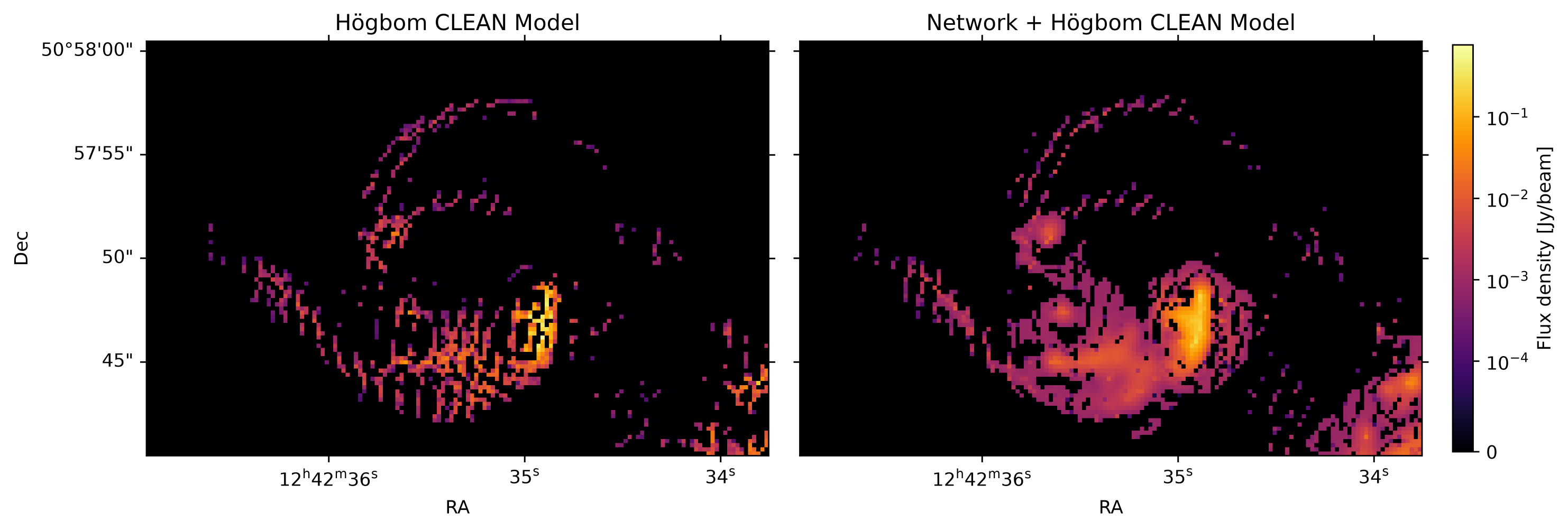}
    \caption{Illustration of the NN-assisted model representation. The H\"ogbom CLEAN model is shown on the left and the model obtained with the network followed by H\"ogbom CLEAN on the right, with a shared colour bar. The hybrid model represents extended emission more smoothly while retaining compact structure. This model comparison illustrates the imaging strategy; it does not show a residual or a difference from the input sky.}
    \label{fig:nn_hogbom_comparison}
\end{figure*}

\paragraph{Illustration.}
The ENZO sky in Fig.~\ref{fig:nn_training_sky} illustrates the mixture of compact bright features, narrow filaments, and broader diffuse emission that motivates a multiscale representation. Figure~\ref{fig:nn_hogbom_comparison} shows how the NN-assisted approach changes the representation of such structure. In the H\"ogbom model, extended emission is traced by clusters and chains of discrete point components. After the network transformation and H\"ogbom refinement, the broader emission appears more continuous, while localized bright features remain distinguishable. Some of the faint, narrow filamentary structure remains represented by discrete components, illustrating that the transformation does not simply smooth the entire model uniformly. This behaviour is consistent with the intended division of labour: the network provides a multiscale representation of extended emission, while H\"ogbom refinement accommodates compact structure. The panels show model images before restoration and provide a qualitative illustration of the representation change.

\subsubsection{Autocorr-CLEAN}
\label{sec:autocorr}

Autocorr-CLEAN constructs adaptive component clusters from the correlation structure of the residual \citep{Mueller2025}. For a residual $\rho\simeq B*z$, the convolution and correlation identities imply
\begin{equation}
    \rho\star\rho
    \simeq
    (B\star B)*(z\star z),
    \label{eq:autocorrelation_problem}
\end{equation}
where $*$ denotes convolution and $\star$ denotes cross-correlation. Thus, estimating the autocorrelation of the remaining emission is itself a deconvolution problem, with the PSF autocorrelation as its kernel.

A subminor CLEAN loop approximately solves Eq.~\ref{eq:autocorrelation_problem} using point components with amplitudes $b_k$ at offsets $\boldsymbol{\ell}_k$. These components define an adaptive template,
\begin{equation}
    K(\boldsymbol{\ell})
    = \sum_k b_k^{\gamma}\,
    \delta(\boldsymbol{\ell}-\boldsymbol{\ell}_k),
    \label{eq:autocorr_template}
\end{equation}
where $\gamma$ controls the relative weighting of the cluster components. The image is represented as in Eq.~\ref{eq:multiscale_model}, but the prescribed templates $K_{s_j}$ are replaced by adaptive templates of the form in Eq.~\ref{eq:autocorr_template}, derived from the approximate solution of the autocorrelation problem. The power transformation provides a heuristic conversion from a correlation model to an image-domain template: for $\gamma>1$, it emphasizes stronger components and can counteract the broader extent of the autocorrelation relative to the underlying emission \citep{Mueller2025}.

Each template is shifted and scaled in a multiscale update on the image residual. The correlation products and component cluster are then refined, and the process repeats. The templates can vary in extent and shape and need not be radially symmetric, although they inherit the point symmetry of the autocorrelation.

Efficiency follows from updating the required correlation products through analytic shift-and-subtract operations, avoiding repeated explicit convolutions inside the minor and subminor iterations. Each image update places a cluster of point components simultaneously. The potential gain therefore depends on whether the work spent maintaining the cluster is smaller than the point-component iterations it replaces. The original study established this behavior in an isolated image-domain setting \citep{Mueller2025}.

Table~\ref{tab:minor_loop_comparison} summarizes the representations and component-selection strategies of the five minor-loop methods. The ordering in Table~\ref{tab:minor_loop_comparison} reflects a qualitative progression in numerical complexity and expected reconstruction accuracy: less flexible basis functions or templates generally permit cheaper minor-loop updates but provide a less expressive representation of extended emission, whereas greater flexibility can improve accuracy at increased computational cost.

\begin{table*}[t]
    \centering
    \caption{Minor-loop algorithms ordered by increasing methodological complexity. NN refinements are described in Sect.~\ref{sec:nn_clean}.}
    \label{tab:minor_loop_comparison}
    \small
    \setlength{\tabcolsep}{4pt}
    \renewcommand{\arraystretch}{1.25}
    \begin{tabular}{@{}>{\raggedright\arraybackslash}p{0.13\textwidth}
                        >{\raggedright\arraybackslash}p{0.24\textwidth}
                        >{\raggedright\arraybackslash}p{0.39\textwidth}
                        >{\raggedright\arraybackslash}p{0.17\textwidth}@{}}
    \toprule
    Algorithm & Image Representation & Component Localization and Optimization & Reference \\
    \midrule
    H\"ogbom & Point components. & Residual peak search; gain-scaled amplitude. & \citet{Hogbom1974} \\
    NN & Learned multiscale maps plus point components. & H\"ogbom search, network prediction, residual check, H\"ogbom refinement. & this work \\
    MS & Templates at fixed scales. & Scale-biased peak search in template-correlated residuals. & \citet{Cornwell2008} \\
    Autocorr & Adaptive component clusters. & Subminor CLEAN of the autocorrelation; cluster-template search and update. & \citet{Mueller2025} \\
    Asp & Gaussians with fitted scales. & MS-like initialization; amplitude and scale optimization. & \citet{Bhatnagar2004,Hsieh2021} \\
    \bottomrule
    \end{tabular}
\end{table*}

\section{Benchmark design}
\label{sec:benchmark}

We assess the interaction between major-loop acceleration and minor-loop deconvolution using six observed datasets spanning different source morphologies, angular scales, and observing configurations. Each dataset is reconstructed with the five minor-loop algorithms summarized in Table~\ref{tab:minor_loop_comparison}, combined with either the Cotton--Schwab (CS) or conjugate-gradient (CG) major-loop scheme. Three configurations control the amount of deconvolution performed between successive visibility-domain residual updates. We perform a total of 126 observed-data reconstructions, allowing us to investigate both the convergence achieved per major cycle and the computational cost of the minor-loop algorithms.

\subsection{Test datasets and imaging parameters}
\label{sec:test_data}

Our selection builds on the benchmarking studies of \citet{Mueller2025,Mueller2026, Hsieh2026}. It includes four main observed narrow-band datasets, covering extended supernova remnants, a radio galaxy with compact and diffuse emission, and a parsec-scale jet. The observed datasets retain the limitations of their existing calibration and therefore test the algorithms under realistic conditions. As an outlook, we additionally consider two wideband and spectral datasets, as well as a VLBI observation of an AGN jet.

The first dataset is the VLA observation of the supernova remnant 3C391 distributed with the CASA continuum-imaging tutorial\footnote{\url{https://casaguides.nrao.edu/index.php?title=VLA_Continuum_Tutorial_3C391-CASA6.4.1}}. It consists of a seven-pointing mosaic observed in D configuration. We use the calibrated measurement set containing the lower-frequency spectral window, with a bandwidth of 128\,MHz around 4.6\,GHz. The combination of extended shell emission, smaller-scale structure, and a spatially varying mosaic response makes this dataset useful for testing deconvolution beyond the single-pointing approximation.

The second dataset contains VLA A-configuration observations of Cygnus~A at 2.0525\,GHz, using only a single 2\,MHz channel. This is the observed narrowband dataset considered by \citet{Mueller2026}. Its bright compact structures and extended radio lobes probe the ability to recover emission on different spatial scales within the same image.

The third dataset is a VLA D-configuration observation of the supernova remnant G055.7+3.4, also used in the adaptive-scale CLEAN tests of \citet{Hsieh2021} and in the study by \citet{Mueller2026}. We use the calibrated, time-averaged measurement set and select spectral window~3, corresponding to a bandwidth of 128\,MHz around 1.84\,GHz. The large angular extent and low surface brightness of the remnant provide a complementary test of extended-emission recovery.

Finally, we use a VLBA observation of 3C120 obtained on 19 August 2018 as part of the MOJAVE monitoring programme \citep{Lister2018}. The dataset contains eight 32\,MHz spectral windows near 15.35\,GHz. Its compact core and fainter jet emission extend the benchmark to milliarcsecond scales and to the different Fourier sampling provided by VLBI.

The main benchmark reconstructions are performed in Stokes~$I$ using continuum imaging with a single intensity term (i.e. CASA's \texttt{nterms=1} configuration). The selected frequency channels are combined without fitting a spectral-index model. Table~\ref{tab:imaging_parameters} summarizes the image sampling, visibility weighting, and gridding configuration. We use the CASA \texttt{mosaic} gridder for 3C391 and the \texttt{standard} gridder for the remaining datasets. Thus, although the framework can accommodate more elaborate instrumental responses, these experiments do not constitute a comparison of wideband or widefield gridding algorithms.

\begin{table*}
\centering
\caption{Dataset selection and imaging parameters. Frequencies denote approximate band centres, except for the single-channel Cygnus~A dataset. The image-size column lists the dimensions used by the different implementations.}
\label{tab:imaging_parameters}
\begin{tabular}{lcccccl}
\hline\hline
Dataset & Array & Frequency & Bandwidth & Image size & Pixel size & Weighting / gridder \\
        &       & [GHz]     & [MHz]     & [pixels]   &            &                     \\
\hline
3C391       & VLA D & 4.60   & 128 & $960^2$--$961^2$   & $2.5''$     & Briggs, $R=0.5$ / mosaic \\
Cygnus A    & VLA A & 2.0525 & 2   & $2048^2$--$2049^2$ & $0.2''$     & Natural / standard \\
G055.7+3.4  & VLA D & 1.84   & 128 & $1280^2$--$1281^2$ & $8.0''$     & Briggs, $R=0$ / standard \\
3C120       & VLBA  & 15.35  & 256 & $1024^2$--$1025^2$ & $0.1$\,mas  & Natural / standard \\
\hline
\end{tabular}
\end{table*}

For multiscale CLEAN, the scale lists, in pixels, are $(0,5,15,45)$ for 3C391, $(0,6,10,30,60)$ for G055.7+3.4, and $(0,10,20,40,80)$ for the remaining datasets, with scales approximately proportional to the beam size. The benchmark compares residual products before a final image-domain primary-beam correction, avoiding the amplification of edge noise associated with that correction.

As an outlook, we additionally consider two datasets outside the main algorithm benchmark. The first is an H\,\textsc{i} observation of NGC628 with the VLA in D configuration (programme 23B-025), already used for a spectral-cube comparison of CS and CG \citep{Mueller2026}. The input measurement set contains 4096 channels near 1.42\,GHz. We reconstruct 100 channels on a $512^2$ pixel grid with $10''$ pixels, using a velocity-grid start of $550\,\mathrm{km\,s^{-1}}$ and spacing of $2\,\mathrm{km\,s^{-1}}$. Imaging uses Briggs weighting with $R=0.5$, the \texttt{standard} gridder, multiscale CLEAN with scales $(0,6,12,18)$ pixels, and primary-beam masking with \texttt{pblimit=0.25}. This complements the single-image continuum tests with channel-dependent line emission.

The second supplementary dataset is a simulated VLA observation of a jet, containing five frequency channels with centres ranging from 1.0 to 1.8\,GHz in steps of 0.2\,GHz (see \citealt{Hsieh2026}). Its compact and extended structure provides a wideband continuum example. We reconstruct it with both \texttt{specmode='mfs'} and \texttt{specmode='mvc'}, using the \texttt{mtmfs} deconvolver with two Taylor terms \citep{Rau2011}. The CASA parameter \texttt{specmode} selects the spectral imaging mode: \texttt{mfs} combines frequencies through multi-frequency synthesis, whereas \texttt{mvc} performs major cycles on a frequency-channel cube and combines the channels for multi-term continuum deconvolution. Both use $512^2$ pixels of size $12''$, natural weighting, the \texttt{standard} gridder, and gain $0.1$. The MVC setup uses five imaging channels starting at 1.0\,GHz with 0.2\,GHz spacing and nearest-neighbour interpolation. The displayed continuum products are the restored intensity and residual of the zeroth Taylor term; spectral-index recovery is not evaluated here.

Among the more sophisticated minor-loop algorithms considered here, only Asp-CLEAN has been extended to wideband continuum imaging beyond a single Taylor term \citep{Hsieh2026}, although this extension has not yet been extensively validated. The standard deconvolver choice for continuum imaging is \texttt{mtmfs}, which can be understood as a spectral extension of classical H\"ogbom CLEAN \citep{Rau2011}. We therefore test only the effect of the major-loop strategy in this regime, using a single fixed minor-loop algorithm.

\subsection{Imaging configurations}
\label{sec:imaging_setups}

The division of work between major and minor loops introduces a trade-off. More extensive deconvolution can improve the model before the next visibility-domain update, but increases the cost of each minor loop and relies longer on its approximate image-domain response. Conversely, frequent major-loop updates refresh the residual more often but incur additional gridding and prediction costs. The CASA parameter \texttt{cycleniter} limits the number of minor-loop deconvolution iterations per image plane before returning to the major loop; stopping thresholds may end the minor loop earlier. We explore this trade-off using three configurations, denoted \texttt{cycleniter\_100}, \texttt{cycleniter\_300}, and \texttt{cycleniter\_1000}.

In the \texttt{cycleniter\_100} configuration, each minor-loop sequence consists of one deconvolution call with a maximum of 100 iterations. The \texttt{cycleniter\_300} configuration permits up to 300 iterations per minor-loop sequence before returning to the major loop. The \texttt{cycleniter\_1000} configuration instead has a ceiling of 1000 iterations per minor loop, but the minor loop usually reaches the noise stopping threshold before this ceiling is reached.

Each configuration is applied to all five minor-loop algorithms with both major-loop schemes. Following initialization, we compare the reconstructions over ten recorded major-loop updates. The nominal minor-iteration count is a control parameter rather than a common measure of computational work: selecting a point component, optimizing an adaptive component, and constructing a clustered update have different costs.

The supplementary cube and wideband comparisons use continuous \texttt{tclean} runs with matched settings within each CS--CG pair, rather than the three configurations above. All specify \texttt{nmajor=10} (at most ten major cycles after the initial residual calculation) and \texttt{cycleniter=100}. These are configured ceilings, not measurements of equal executed minor-loop work.

\section{Results}
\label{sec:results}

\subsection{Synthetic baseline consistency check}
\label{sec:synthetic_consistency}

\begin{figure*}[t]
    \centering
    \includegraphics[width=\textwidth]{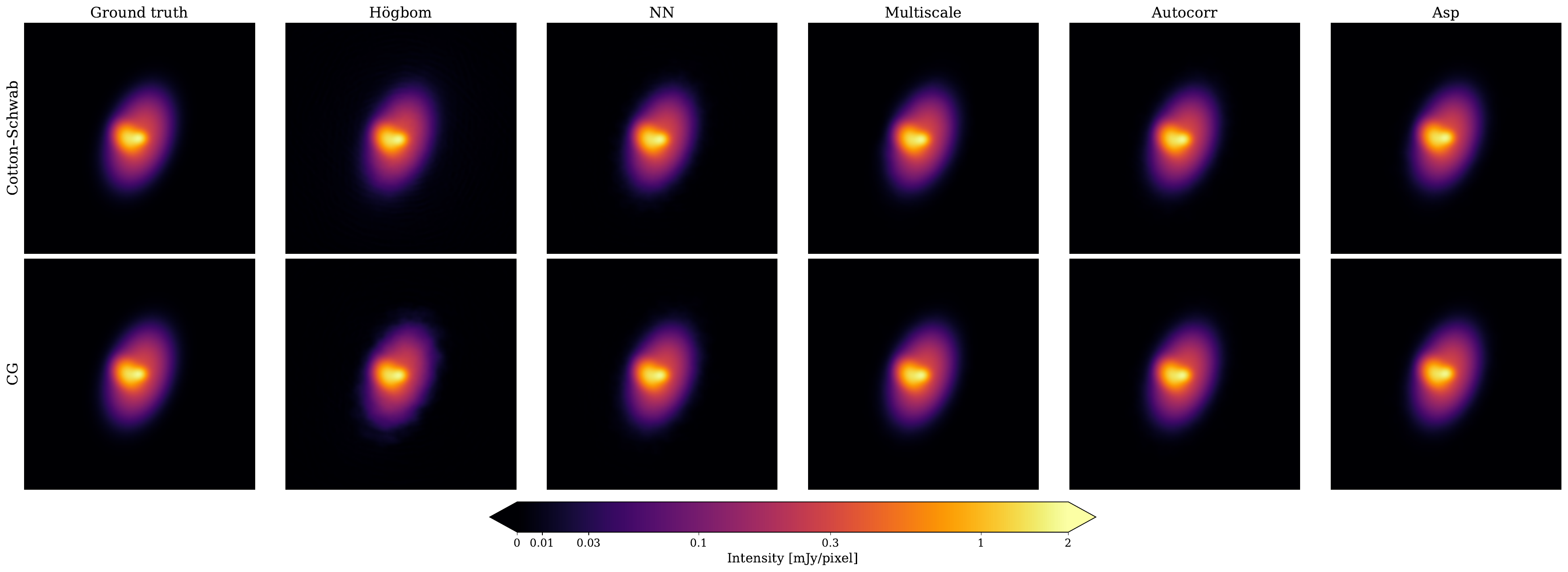}
    \caption{Synthetic input sky and final restored reconstructions. The left column shows the ground truth convolved with the common restoring beam ($1.82\arcsec\times1.65\arcsec$); the remaining columns show H\"ogbom, NN, Multiscale, Autocorr, and Asp, respectively. The upper and lower rows use Cotton--Schwab and CG major-loop updates. Each panel covers the central $40\arcsec$ field at $0.2\arcsec$ sampling. All panels share the same intensity scale and inverse-hyperbolic-sine stretch; colourbar values are in mJy per pixel.}
    \label{fig:synthetic_images}
\end{figure*}

We first perform a consistency check by validating the algorithm combinations in a controlled setting where the ground-truth sky is known. For this purpose, we construct a synthetic sky containing a point source and two elliptical Gaussians, with a total integrated flux density of $1\,\mathrm{Jy}$. The point source contributes $0.1\,\mathrm{Jy}$ at the field centre. A compact Gaussian contributes $0.3\,\mathrm{Jy}$, has an intrinsic FWHM of $3''\times2''$ and a position angle of $30^\circ$ east of north, and is displaced $2''$ east of the centre. A more extended Gaussian contributes $0.6\,\mathrm{Jy}$ at the centre, with FWHM $10''\times6''$ and position angle $-20^\circ$. This superposition tests the simultaneous recovery of unresolved, compact, and diffuse emission. The beam-convolved version of the intrinsic sky is shown in the left column of Fig.~\ref{fig:synthetic_images}.

Synthetic visibilities are predicted with the CASA simulator on the sampling of the Cygnus~A measurement set described in Sect.~\ref{sec:test_data}, retaining its baseline coordinates, observing times, flags, and weights. The observation contains one $2\,\mathrm{MHz}$ channel centred at $2.0525\,\mathrm{GHz}$. The model is placed at the observation's phase centre, and its largest component is supported by the available short baselines. We add thermal noise but no calibration corruption, and we apply no primary-beam attenuation, so this experiment isolates reconstruction behaviour under the adopted Fourier response. Imaging uses natural weighting, the standard gridder, and $0.2''$ pixels on the approximately $2048^2$ imaging grids. All ten major--minor-loop combinations are evaluated with the \texttt{cycleniter\_100} configuration over ten recorded major-loop updates.

\begin{figure*}[tp]
    \centering
    \includegraphics[width=\textwidth,height=0.82\textheight,keepaspectratio]{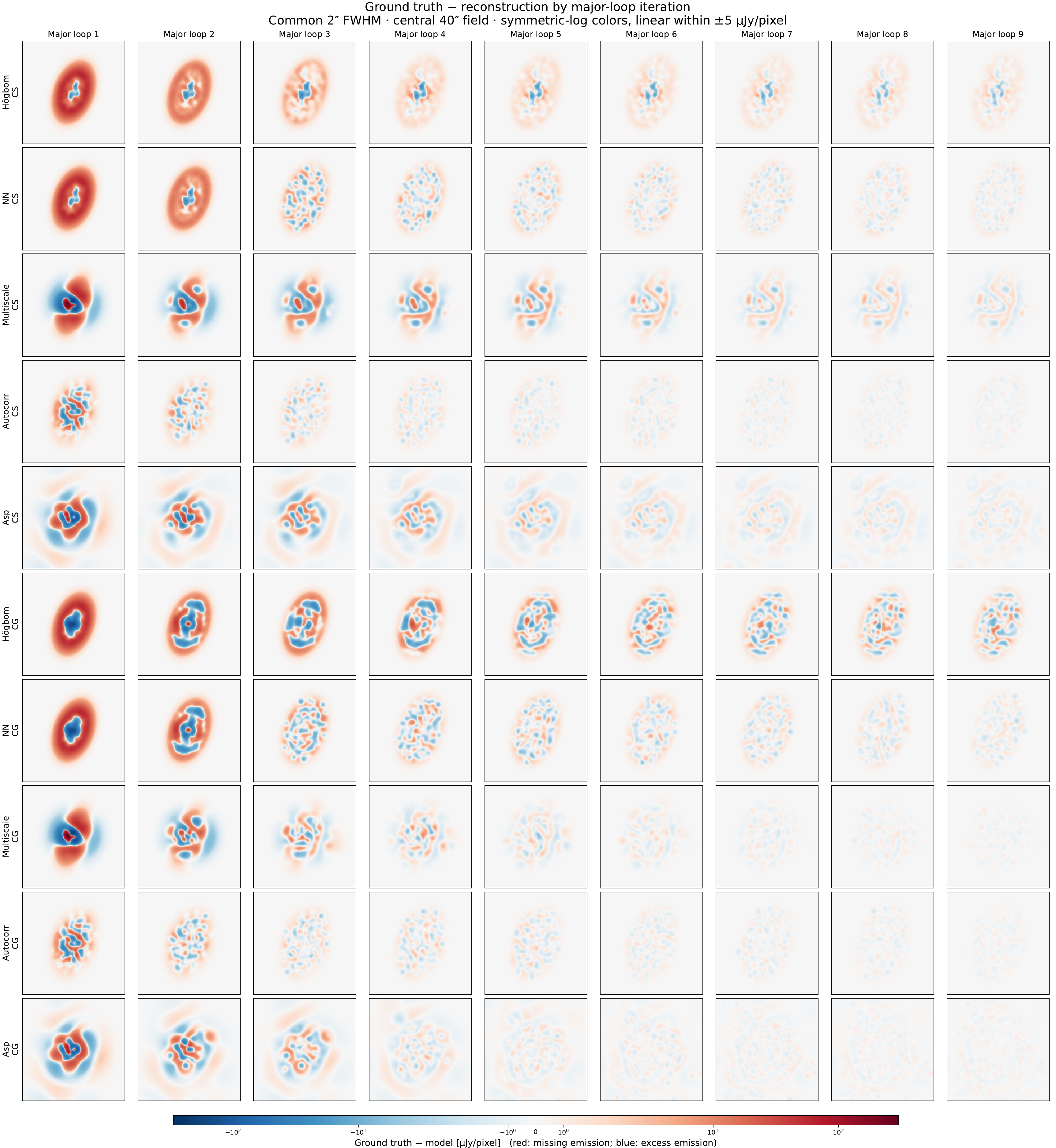}
    \caption{Ground truth minus accumulated model for the synthetic observation at recorded major-loop iterations 1--9. The upper five rows use Cotton--Schwab and the lower five CG; each block shows H\"ogbom, NN, Multiscale, Autocorr, and Asp from top to bottom. The input sky and models are smoothed to a common circular $2\arcsec$ FWHM and registered on the $0.2\arcsec$ reconstruction grid; each panel shows the central $40\arcsec$ field. Red indicates missing emission and blue excess emission. All panels use the same symmetric logarithmic colour scale, linear within $\pm5\,\mu$Jy per pixel. The differences use the model alone, without adding the residual or fitting a flux normalization.}
    \label{fig:synthetic_truth_difference_iterations}
\end{figure*}

The synthetic observation provides a baseline consistency check because its input sky is known. To first order, all five minor-loop algorithms, combined with either Cotton--Schwab or CG, recover essentially the same source morphology within the adopted iteration budget (Fig.~\ref{fig:synthetic_images}). The compact and diffuse components are reproduced in all final restored images. Differences become apparent at the level of the weaker image structure. We show the difference between the true sky image and the recovered image at each major-loop iteration for every algorithm combination in Fig.~\ref{fig:synthetic_truth_difference_iterations}. At this level, the methods that account for emission on multiple spatial scales generally improve over plain H\"ogbom CLEAN, as expected for a sky containing both compact and extended emission.

\begin{figure*}[tp]
    \centering
    \includegraphics[width=\textwidth,height=0.82\textheight,keepaspectratio]{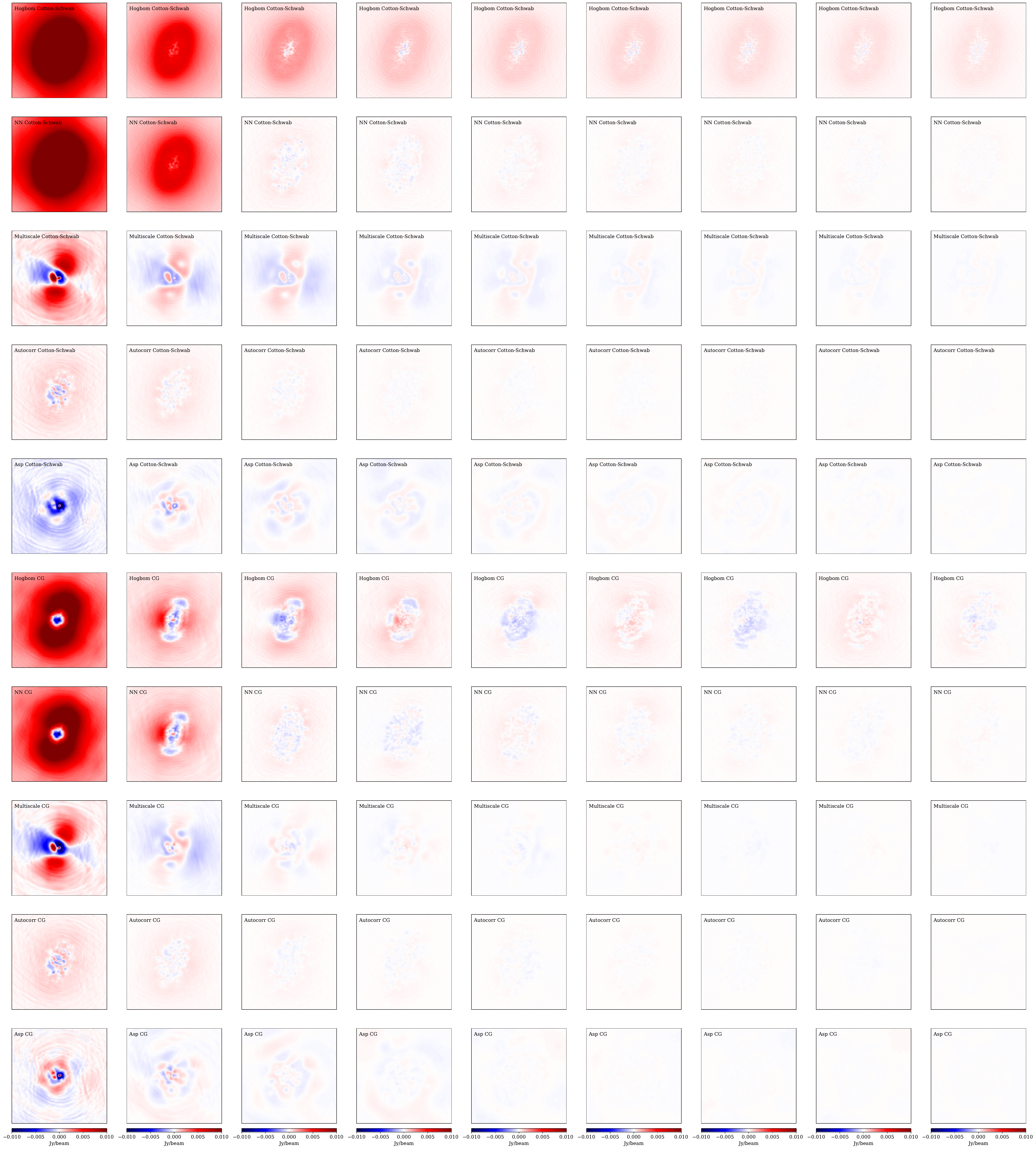}
    \caption{Synthetic residual images at recorded major-loop iterations 1--9, from left to right. The upper five rows show Cotton--Schwab and the lower five CG, with H\"ogbom, NN, Multiscale, Autocorr, and Asp in each block. Each panel shows the central $40\arcsec$ field. A common linear colour scale spans $-0.01$ to $+0.01$\,Jy\,beam$^{-1}$; values outside this interval are saturated.}
    \label{fig:synthetic_residuals}
\end{figure*}

The more pronounced distinction is the number of major-loop updates needed to approach the final reconstruction. We assess this using two complementary diagnostics: the difference between the accumulated model and the known sky (Fig.~\ref{fig:synthetic_truth_difference_iterations}), and the residual recomputed in the major loop (Fig.~\ref{fig:synthetic_residuals}). The former measures reconstruction accuracy at the adopted common resolution, whereas the latter diagnoses the remaining mismatch to the data through its image-domain projection. These diagnostics need not rank the algorithms identically, because agreement with the sampled visibilities does not uniquely determine the sky brightness distribution. Here, convergence speed refers to progress per major-loop iteration, rather than elapsed runtime.

The difference maps show that Multiscale+CG and Autocorr approach the known sky particularly rapidly. For example, after registration and smoothing to a common circular $2\arcsec$ FWHM, the relative image error within the central $40\arcsec$ field falls below $1\%$ by iteration 3 for Autocorr with either major-loop scheme, compared with iteration 6 for H\"ogbom+CS. The residual maps likewise show that several of the more elaborate minor-loop methods remove the source-shaped residual structure in fewer major-loop updates. By the final iteration, all reconstructions are close to the ground truth: relative image errors measured as the RMS difference divided by the norm of the ground truth image are approximately $0.2$--$1.2\%$ under this evaluation. The principal distinction is therefore how quickly the algorithms approach an accurate reconstruction, rather than a substantial difference in the final recovered morphology.

The improvement obtained by CG for several minor-loop methods, together with the more effective recovery of extended emission by scale-sensitive updates, supports two complementary routes to faster convergence: improving the major-loop search strategy, or obtaining a more effective deconvolution update within each minor loop. The latter can be achieved through a representation better suited to extended emission or by deconvolving more deeply before the next major-loop update. These trends are consistent with earlier work on clustered and adaptive-scale components \citep{Mueller2025,Hsieh2026} and accelerated major-loop strategies \citep{Mueller2026}. Their practical balance depends on the additional cost of the minor-loop update and is examined further in Sects.~\ref{sec:observed_convergence},~\ref{sec:stopping_dependence} and~\ref{sec:computational_cost}.

As the reconstructions approach the known sky, the additional benefit of combining improvements in both loops becomes less pronounced. In particular, the late-stage differences between CS and CG with Autocorr are small, and both major-loop schemes yield essentially the same reconstruction to the accuracy relevant here. The diminishing performance improvement is consistent with saturation of the attainable imaging accuracy in this test, rather than divergence. CG yields smaller final errors than CS in most cases, but this improvement is not universal (Fig.~\ref{fig:synthetic_truth_difference_iterations}). Approximate minor-loop solutions can degrade Hessian conjugacy, particularly when point components poorly represent diffuse emission. Restarting is available in CG-CLEAN \citep{Mueller2026}, but was not tuned by dataset, to preserve a uniform comparison.

Overall, this synthetic test serves as a consistency check: all algorithm combinations appear to converge towards similar reconstructions of the known sky, although the number of major-loop iterations required to approach that result differs. The main distinction is therefore their speed of convergence, rather than a substantial difference in the final reconstructed image. In particular, more advanced major- and minor-loop algorithms achieve smaller residuals faster without producing divergent source structures or fitting noise.

\subsection{Convergence of the major- and minor-loop combinations}
\label{sec:observed_convergence}

We next examine whether the behaviour established in the synthetic consistency check carries over to observed data. The VLA datasets considered here are not idealized or perfectly calibrated test cases: they retain noise and residual calibration errors from their existing data reduction. These imperfections are relevant to practical imaging, since a deconvolution algorithm must operate in their presence and cannot necessarily remove them by improving the sky model alone. Unlike the synthetic example, the true sky brightness distribution is unknown, so we cannot assess reconstruction accuracy by subtracting a ground-truth image.

\begin{figure*}[tp]
    \centering
    \includegraphics[width=\textwidth,height=0.82\textheight,keepaspectratio]{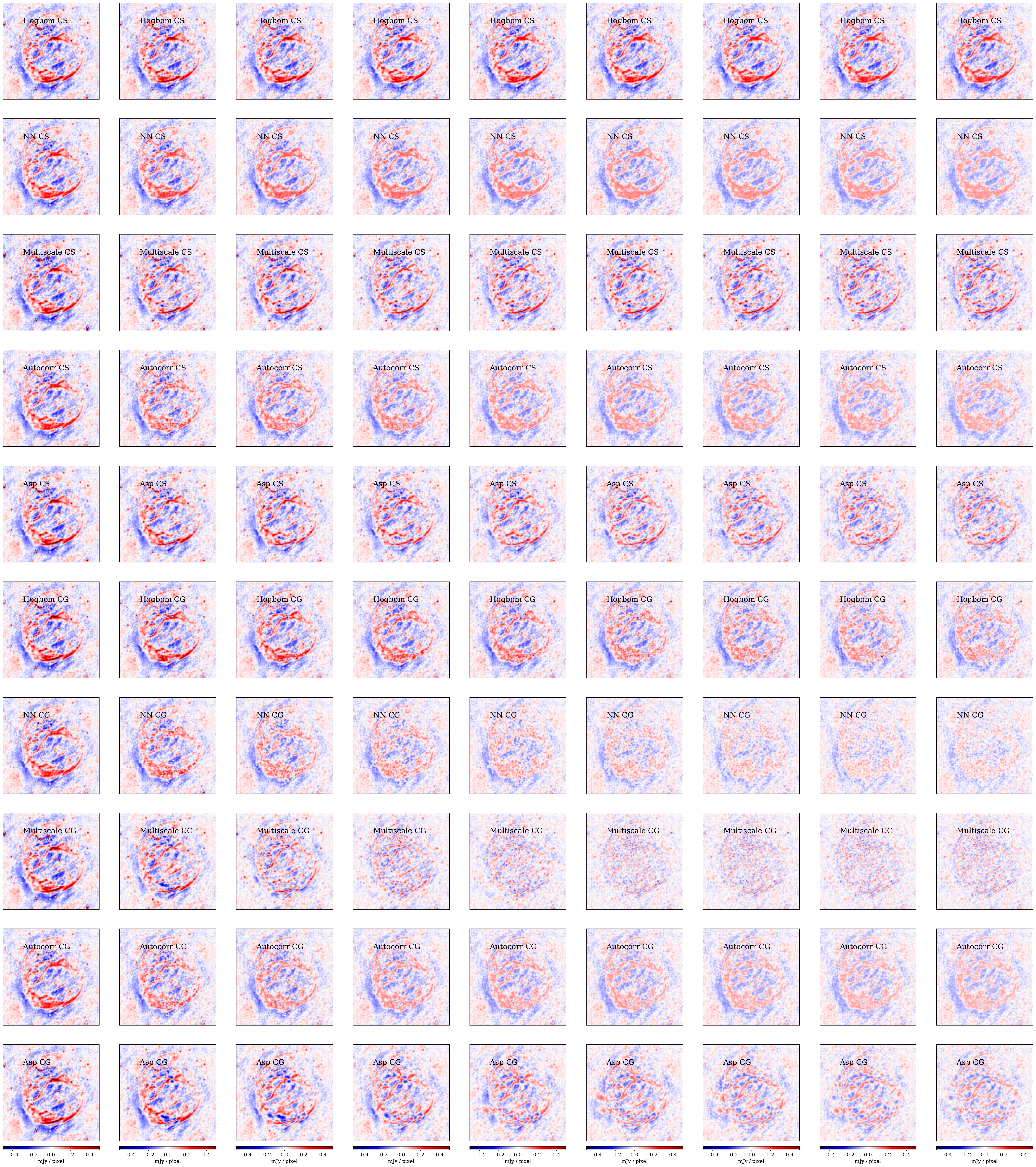}
    \caption{Residual-image evolution for G055.7+3.4 in the \texttt{cycleniter\_100} configuration. Columns show recorded major-loop iterations 1--9 from left to right. The upper five rows use Cotton--Schwab and the lower five CG. Within each block, the minor-loop algorithms are H\"ogbom, NN, Multiscale, Autocorr, and Asp, from top to bottom. All panels share the same field of view and linear colour scale for this dataset; residual values outside the displayed range are saturated.}
    \label{fig:g55_residuals}
\end{figure*}

\begin{figure*}[tp]
    \centering
    \includegraphics[width=\textwidth,height=0.82\textheight,keepaspectratio]{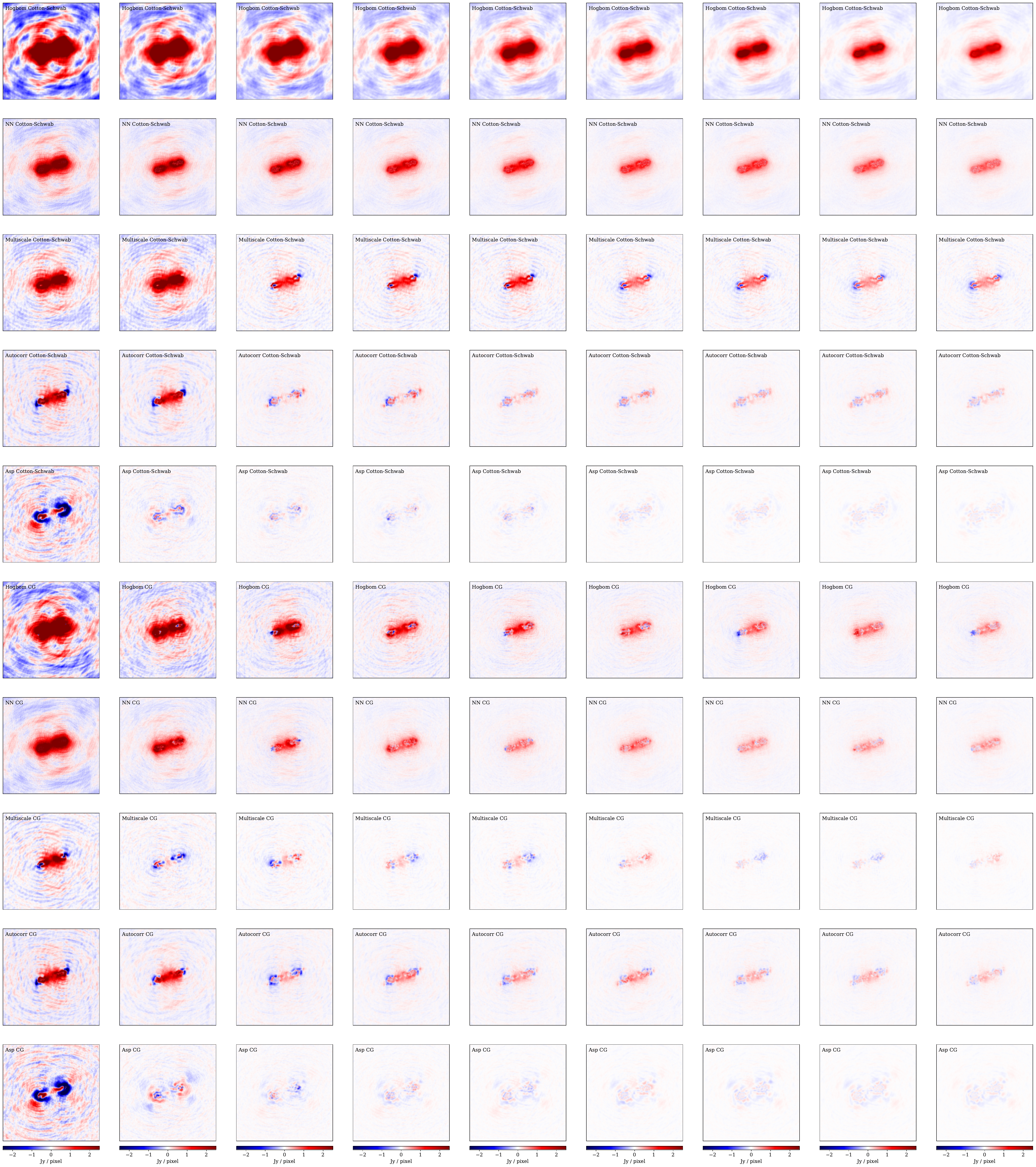}
    \caption{Residual-image evolution for Cygnus~A in the \texttt{cycleniter\_100} configuration. Columns show recorded major-loop iterations 1--9 from left to right. The upper five rows use Cotton--Schwab and the lower five CG. Within each block, the minor-loop algorithms are H\"ogbom, NN, Multiscale, Autocorr, and Asp, from top to bottom. All panels share the same field of view and linear colour scale for this dataset; residual values outside the displayed range are saturated.}
    \label{fig:cyga_residuals}
\end{figure*}

\begin{figure*}[tp]
    \centering
    \includegraphics[width=\textwidth,height=0.82\textheight,keepaspectratio]{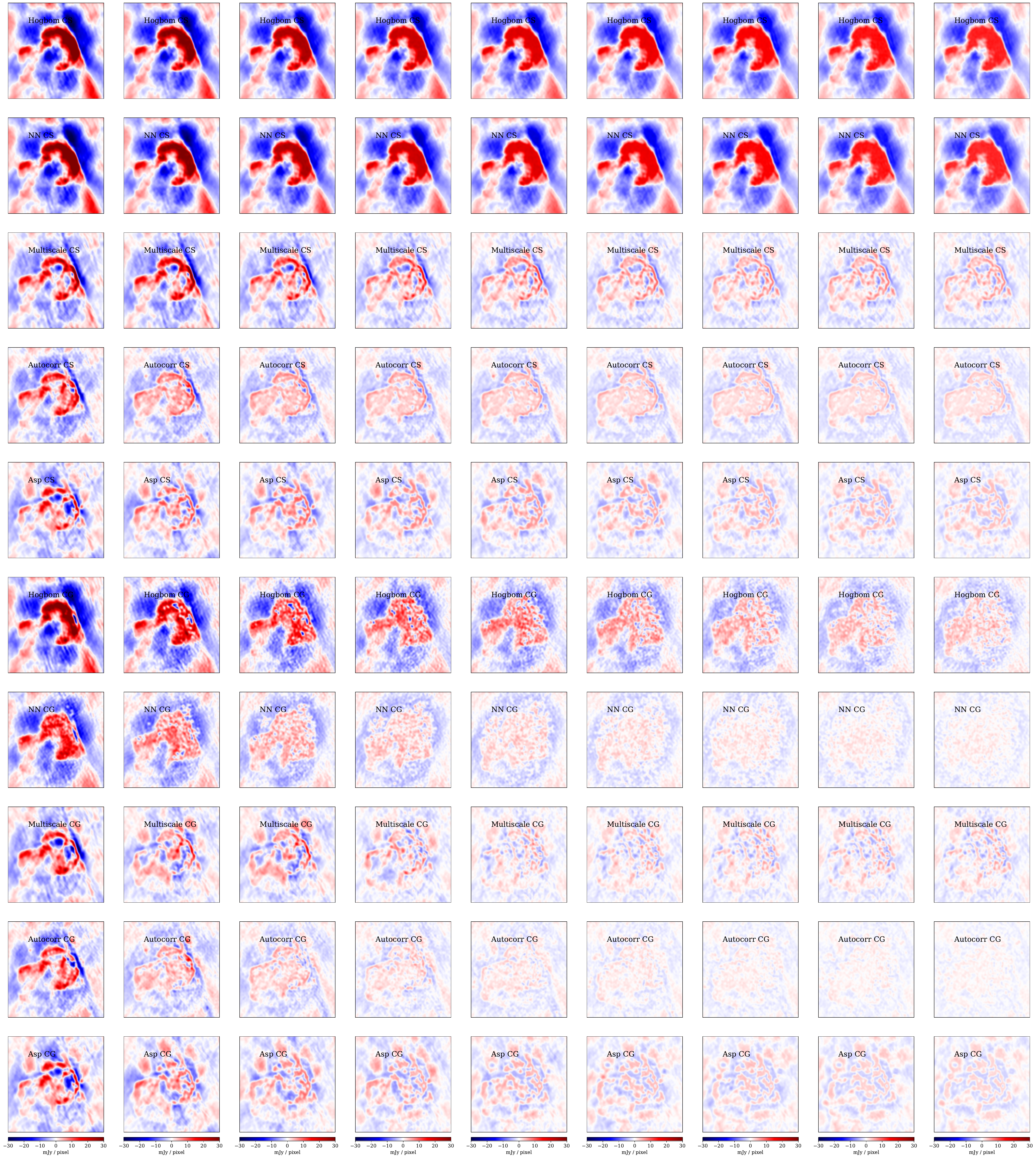}
    \caption{Residual-image evolution for 3C391 in the \texttt{cycleniter\_100} configuration. Columns show recorded major-loop iterations 1--9 from left to right. The upper five rows use Cotton--Schwab and the lower five CG. Within each block, the minor-loop algorithms are H\"ogbom, NN, Multiscale, Autocorr, and Asp, from top to bottom. All panels share the same field of view and linear colour scale for this dataset; residual values outside the displayed range are saturated.}
    \label{fig:3c391_residuals}
\end{figure*}

\begin{figure*}[tp]
    \centering
    \includegraphics[width=\textwidth]{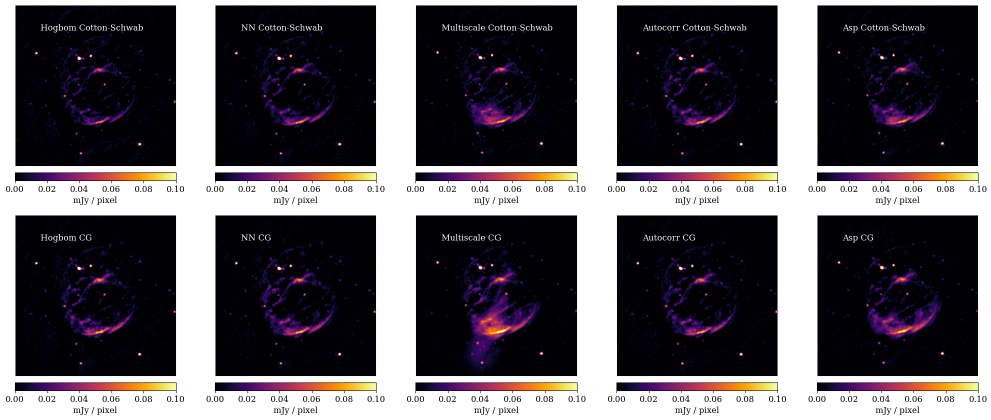}
    \caption{Final restored images of G055.7+3.4 in the \texttt{cycleniter\_100} configuration. Columns show H\"ogbom, NN, Multiscale, Autocorr, and Asp, from left to right. The upper row uses Cotton--Schwab major-loop updates and the lower row CG. All panels use the same displayed field and linear intensity scale for this dataset. These images complement the residual sequence in Fig.~\ref{fig:g55_residuals}.}
    \label{fig:g55_images}
\end{figure*}

\begin{figure*}[tp]
    \centering
    \includegraphics[width=\textwidth]{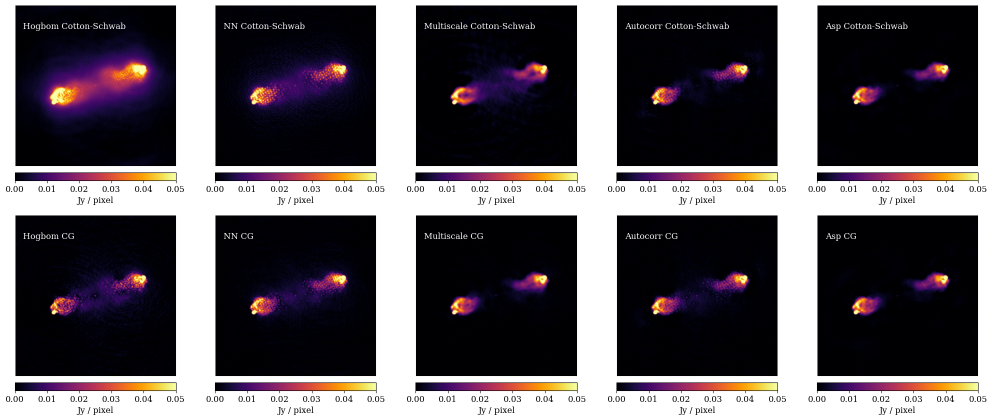}
    \caption{Final restored images of Cygnus~A in the \texttt{cycleniter\_100} configuration. Columns show H\"ogbom, NN, Multiscale, Autocorr, and Asp, from left to right. The upper row uses Cotton--Schwab major-loop updates and the lower row CG. All panels use the same displayed field and linear intensity scale for this dataset. These images complement the residual sequence in Fig.~\ref{fig:cyga_residuals}.}
    \label{fig:cyga_images}
\end{figure*}

\begin{figure*}[tp]
    \centering
    \includegraphics[width=\textwidth]{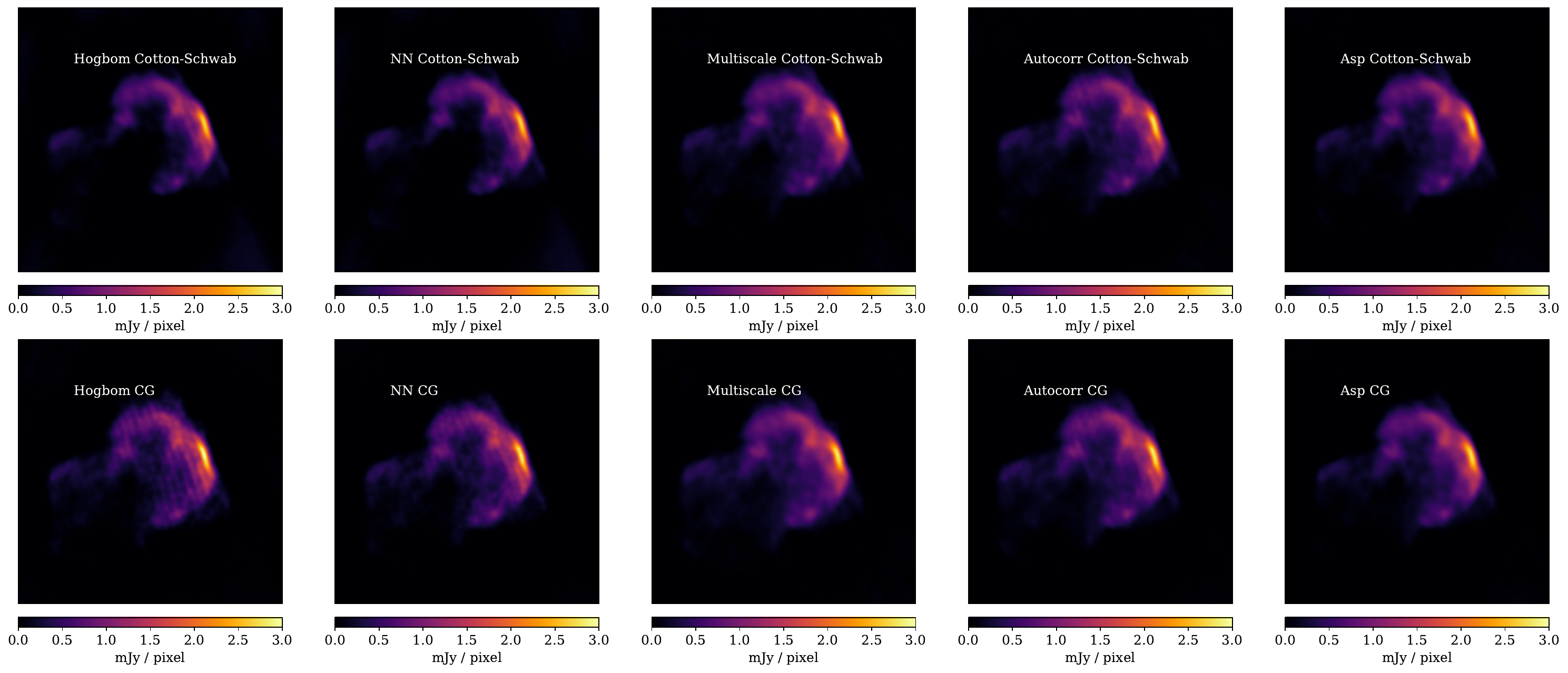}
    \caption{Final restored images of 3C391 in the \texttt{cycleniter\_100} configuration. Columns show H\"ogbom, NN, Multiscale, Autocorr, and Asp, from left to right. The upper row uses Cotton--Schwab major-loop updates and the lower row CG. All panels use the same displayed field and linear intensity scale for this dataset. These images complement the residual sequence in Fig.~\ref{fig:3c391_residuals}.}
    \label{fig:3c391_images}
\end{figure*}

We therefore use the major-loop residuals to assess the quality of the data fit, while inspecting the reconstructed source morphology to check that residual reduction is accompanied by a plausible image. Figures~\ref{fig:g55_residuals}--\ref{fig:3c391_residuals} show the residual sequences for G055.7+3.4, Cygnus~A, and 3C391 in the \texttt{cycleniter\_100} configuration; Figs.~\ref{fig:g55_images}--\ref{fig:3c391_images} show the final restored images. Examining both helps identify cases where fitting the data more closely might instead introduce spurious image structure. Colour scales are fixed within each dataset to facilitate comparisons of the residual evolution.

As in the synthetic test, all combinations recover the same principal source morphology. The supernova-remnant shells and the two-lobed structure of Cygnus~A are recognizable throughout, with differences concentrated in diffuse emission, fine structure, and remaining imaging artifacts. This broad agreement is consistent with the algorithms approaching similar images without divergence. The more substantial distinction is their speed of convergence: the persistence of source-shaped residuals depends strongly on both the major-loop scheme and the minor-loop algorithm.

The overall pattern follows the synthetic results. More effective minor-loop updates generally remove residual structure more rapidly than plain H\"ogbom CLEAN. Autocorr and Asp appear to perform best overall. For a fixed minor-loop choice, CG also removes structure from the residual faster than CS. In several comparisons, particularly for H\"ogbom and NN on Cygnus~A and 3C391, changing the major-loop scheme makes a larger difference than changing between minor-loop methods at fixed CS. Thus, the major-loop heuristic can be at least as important as the choice of deconvolution algorithm. The improvement is evident in the residual structure and the appearance of the restored images.

The additional gains diminish once a combination has already removed most of the readily modeled structure. Multiscale, Autocorr, and Asp all yield effective reconstructions with CG, and their differences between successive major-loop iterations are less pronounced at late stages than at the start of convergence. Multiscale leaves more residual structure with CS, whereas Autocorr and Asp can already perform well with that major-loop scheme. This is consistent with the saturation interpretation seen in the synthetic comparison: combining two effective updates need not produce a large further improvement once the reconstruction is already close to the accuracy attainable under the adopted settings. In observed data, noise and residual calibration errors may also limit the benefit of further deconvolution, although these figures do not isolate the origin of the remaining residuals.

There are qualifications to this pattern. In Cygnus~A, Autocorr and Asp do not gain a smaller final residual norm from CG in the \texttt{cycleniter\_100} configuration; both already fit the data effectively with CS. For G055.7+3.4, differences in the recovered diffuse emission remain visible, so the apparent late-stage similarity should not be taken to mean that the methods recover all spatial scales equally well. These examples reinforce that the benefit of a major-loop update depends on the minor-loop reconstruction it is given and on the structure that remains to be fitted.

NN is a potentially attractive alternative to the multiscale methods, but its performance is less consistent across these examples. With CG on 3C391, it approaches the residual quality of Autocorr and attains a smaller final residual norm than Multiscale or Asp. With CS on the same dataset, however, its residual remains close to that of H\"ogbom, and it does not match the best multiscale combinations in Cygnus~A. Its relatively small measured minor-loop contribution in the timing comparison makes this an interesting option, but performance may be limited by the efficacy of the training, i.e. how much the training data set resembles the on-sky emission. The results therefore support NN as a promising alternative whose advantages depend on the dataset and major-loop scheme, rather than a consistently superior replacement for multiscalar deconvolution.

\subsection{Dependence on minor-loop stopping}
\label{sec:stopping_dependence}

\begin{figure*}[tp]
    \centering
    \includegraphics[width=\textwidth,height=0.82\textheight,keepaspectratio]{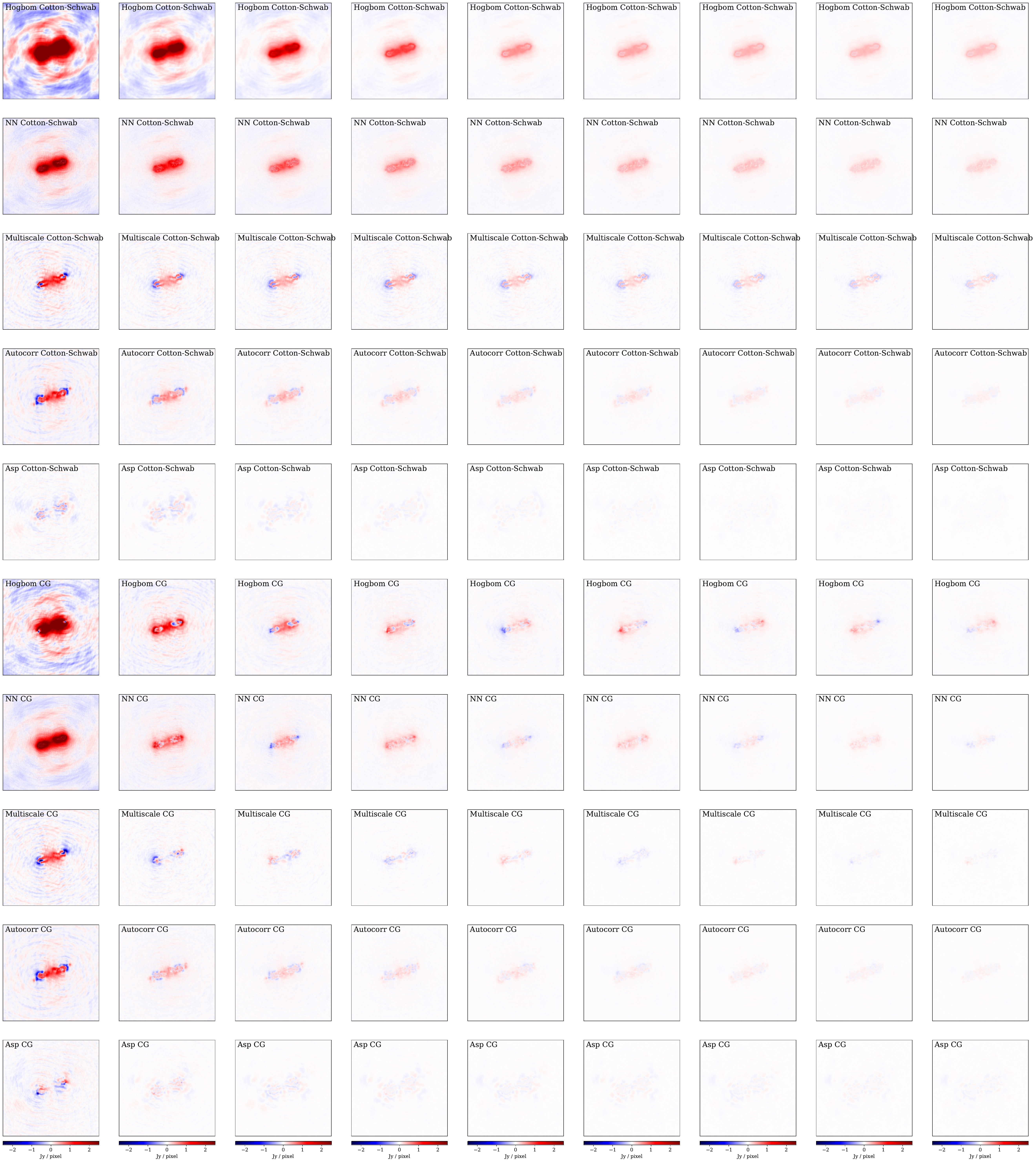}
    \caption{Residual-image evolution for Cygnus~A in the \texttt{cycleniter\_300} configuration. Columns show recorded major-loop iterations 1--9 from left to right. The upper five rows use Cotton--Schwab and the lower five CG; each block contains H\"ogbom, NN, Multiscale, Autocorr, and Asp, from top to bottom. The panel ordering and fixed linear colour limits match the \texttt{cycleniter\_100} comparison in Fig.~\ref{fig:cyga_residuals}. Residual values outside the displayed range are saturated.}
    \label{fig:cyga_300_residuals}
\end{figure*}

\begin{figure*}[tp]
    \centering
    \includegraphics[width=\textwidth,height=0.82\textheight,keepaspectratio]{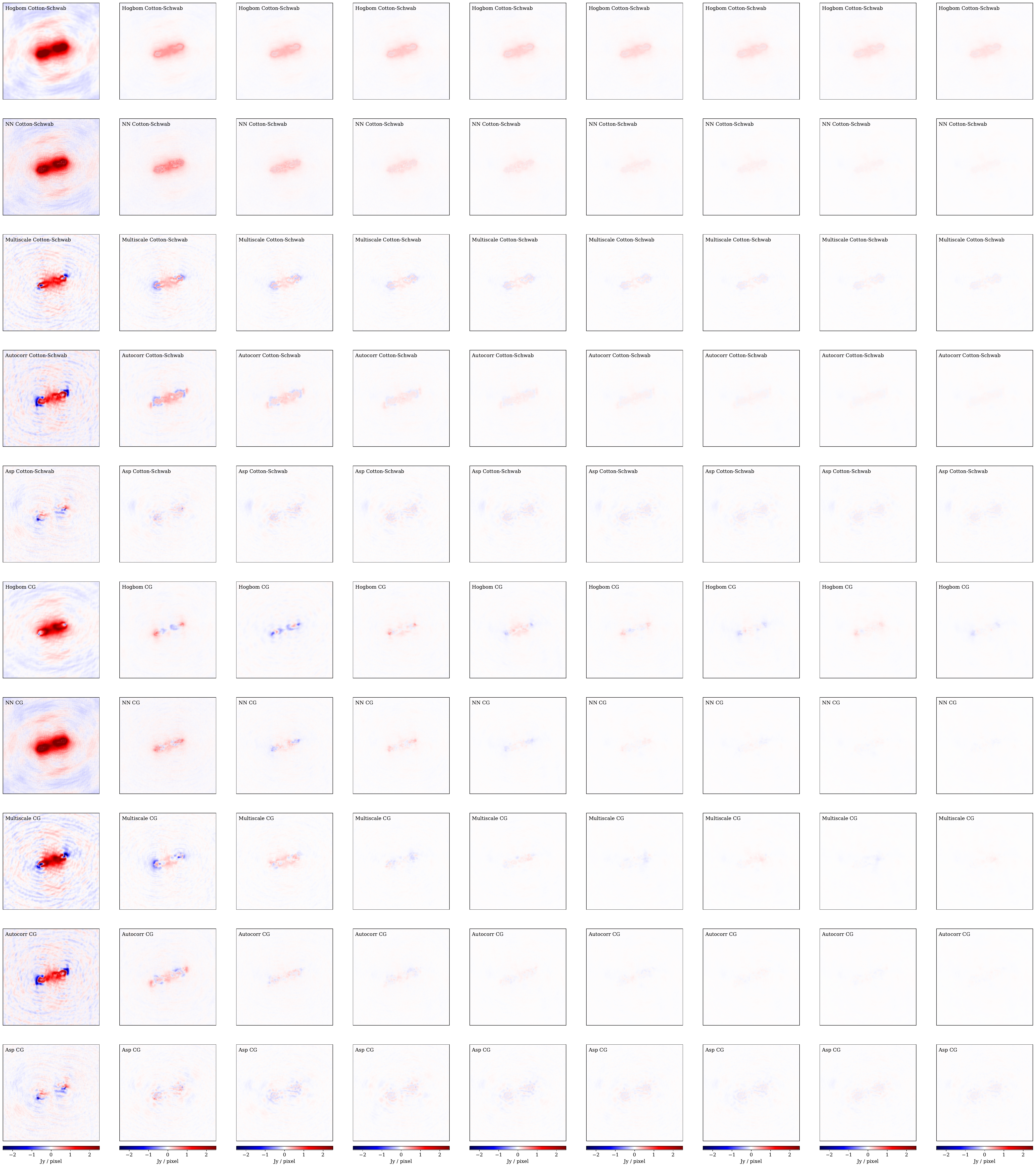}
    \caption{Residual-image evolution for Cygnus~A in the \texttt{cycleniter\_1000} configuration. Columns show recorded major-loop iterations 1--9 from left to right. The upper five rows use Cotton--Schwab and the lower five CG; each block contains H\"ogbom, NN, Multiscale, Autocorr, and Asp, from top to bottom. The panel ordering and fixed linear colour limits match the \texttt{cycleniter\_100} comparison in Fig.~\ref{fig:cyga_residuals}. Residual values outside the displayed range are saturated.}
    \label{fig:cyga_thresh_residuals}
\end{figure*}

\begin{figure*}[tp]
    \centering
    \includegraphics[width=\textwidth]{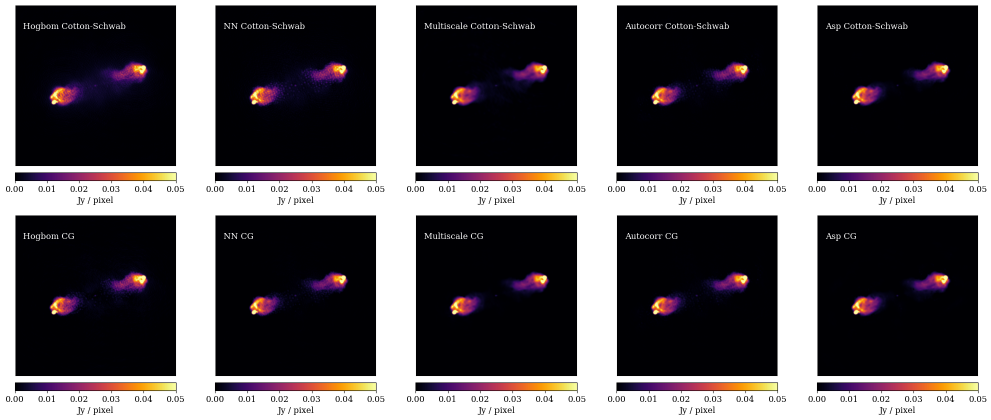}
    \caption{Final restored images of Cygnus~A in the \texttt{cycleniter\_300} configuration. Columns show H\"ogbom, NN, Multiscale, Autocorr, and Asp, from left to right; the upper row uses Cotton--Schwab and the lower row CG. The displayed field and fixed linear intensity scale match the \texttt{cycleniter\_100} images in Fig.~\ref{fig:cyga_images}. These images complement the residual sequence in Fig.~\ref{fig:cyga_300_residuals}.}
    \label{fig:cyga_300_images}
\end{figure*}

\begin{figure*}[tp]
    \centering
    \includegraphics[width=\textwidth]{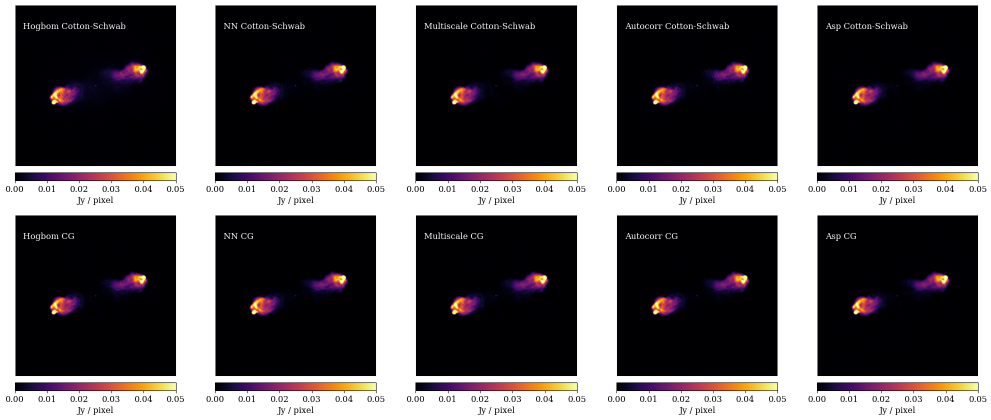}
    \caption{Final restored images of Cygnus~A in the \texttt{cycleniter\_1000} configuration. Columns show H\"ogbom, NN, Multiscale, Autocorr, and Asp, from left to right; the upper row uses Cotton--Schwab and the lower row CG. The displayed field and fixed linear intensity scale match the \texttt{cycleniter\_100} images in Fig.~\ref{fig:cyga_images}. These images complement the residual sequence in Fig.~\ref{fig:cyga_thresh_residuals}.}
    \label{fig:cyga_thresh_images}
\end{figure*}

We first use Cygnus~A to examine how the stopping rule changes the balance between major- and minor-loop work. The residual sequences for \texttt{cycleniter\_300} and \texttt{cycleniter\_1000} (Figs.~\ref{fig:cyga_300_residuals} and~\ref{fig:cyga_thresh_residuals}) are compared with the \texttt{cycleniter\_100} sequence in Fig.~\ref{fig:cyga_residuals}. Allowing more deconvolution between successive major-loop updates generally removes the source-shaped residual structure in fewer major-loop iterations. This confirms the second route to improved convergence identified above: more effective work within each minor loop can bring the reconstruction closer to the same well-fitted image before the next major-loop update. The corresponding final restored images are shown in Figs.~\ref{fig:cyga_300_images} and~\ref{fig:cyga_thresh_images}, using the same field of view and intensity scale as the \texttt{cycleniter\_100} images in Fig.~\ref{fig:cyga_images}. These comparisons show that the smaller residuals are not accompanied by a divergent model structure. All imaging algorithms still converge to almost the same final restored structure, but at different rates.

The dependence on the major- and minor-loop algorithms remains broadly consistent with Sect.~\ref{sec:observed_convergence}. CG and the more effective minor-loop methods (i.e. Autocorr) generally approach small residuals sooner, but their additional advantage becomes less pronounced when deeper deconvolution has already removed most of the recoverable source structure. Several combinations consequently reach a regime of diminishing improvement after fewer major-loop updates. The main effect is therefore a change in the approach to a similar reconstruction, rather than evidence for a fundamentally different final image. Progress per major-loop iteration should again be distinguished from progress per unit time, since deeper minor-loop sequences require additional computation.

\begin{figure*}[tp]
    \centering
    \includegraphics[width=\textwidth,height=0.82\textheight,keepaspectratio]{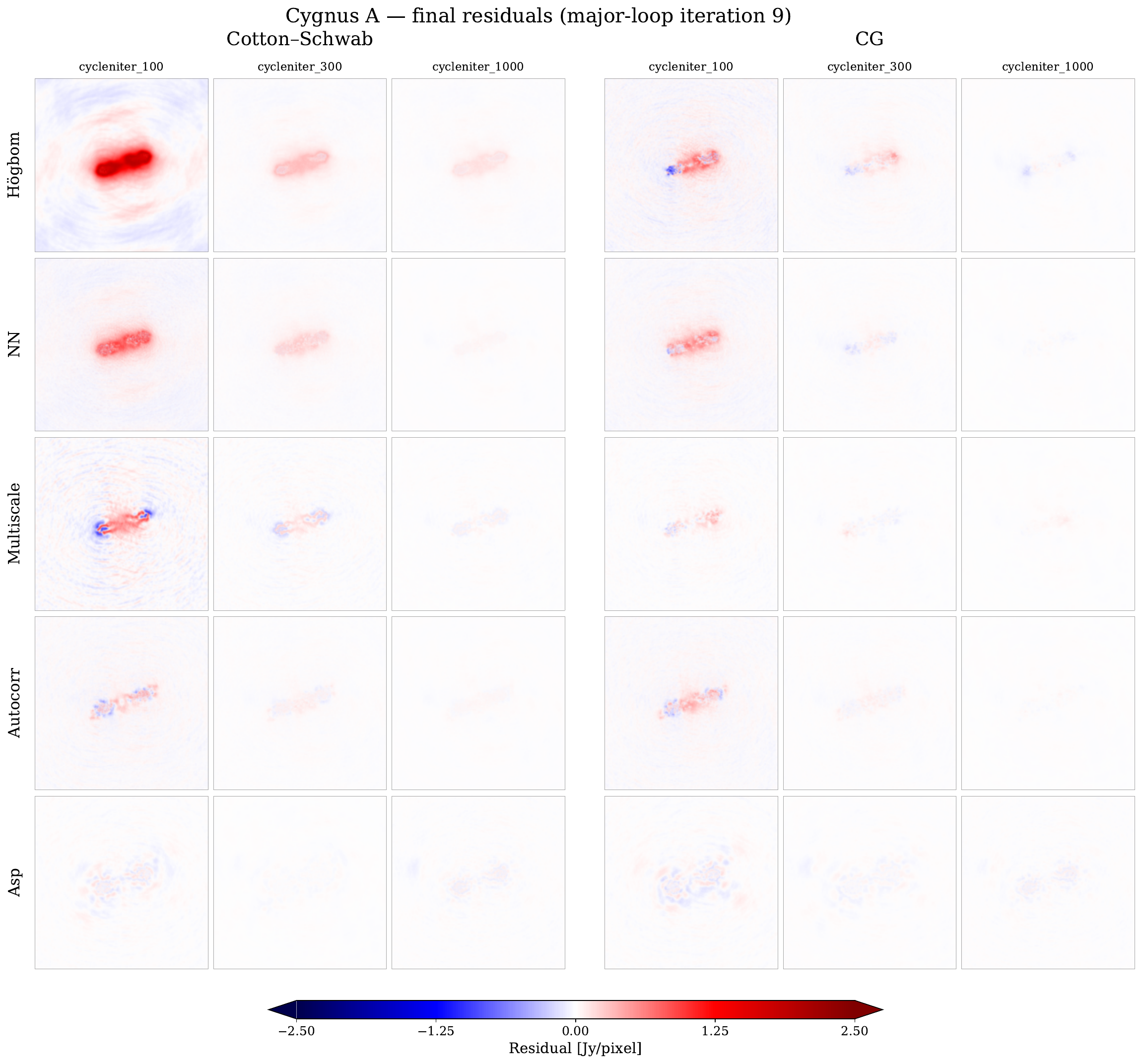}
    \caption{Final residual maps of Cygnus~A at recorded major-loop iteration 9 for the three stopping configurations. Rows show H\"ogbom, NN, Multiscale, Autocorr, and Asp, from top to bottom. The left three columns use Cotton--Schwab and the right three CG; each block shows \texttt{cycleniter\_100}, \texttt{cycleniter\_300}, and \texttt{cycleniter\_1000}, from left to right. All 30 panels share the field of view, sampling, and fixed linear colour scale of the corresponding residual-sequence plots. Values outside the displayed range are saturated.}
    \label{fig:cyga_stopping_residuals}
\end{figure*}

\begin{figure*}[tp]
    \centering
    \includegraphics[width=\textwidth,height=0.82\textheight,keepaspectratio]{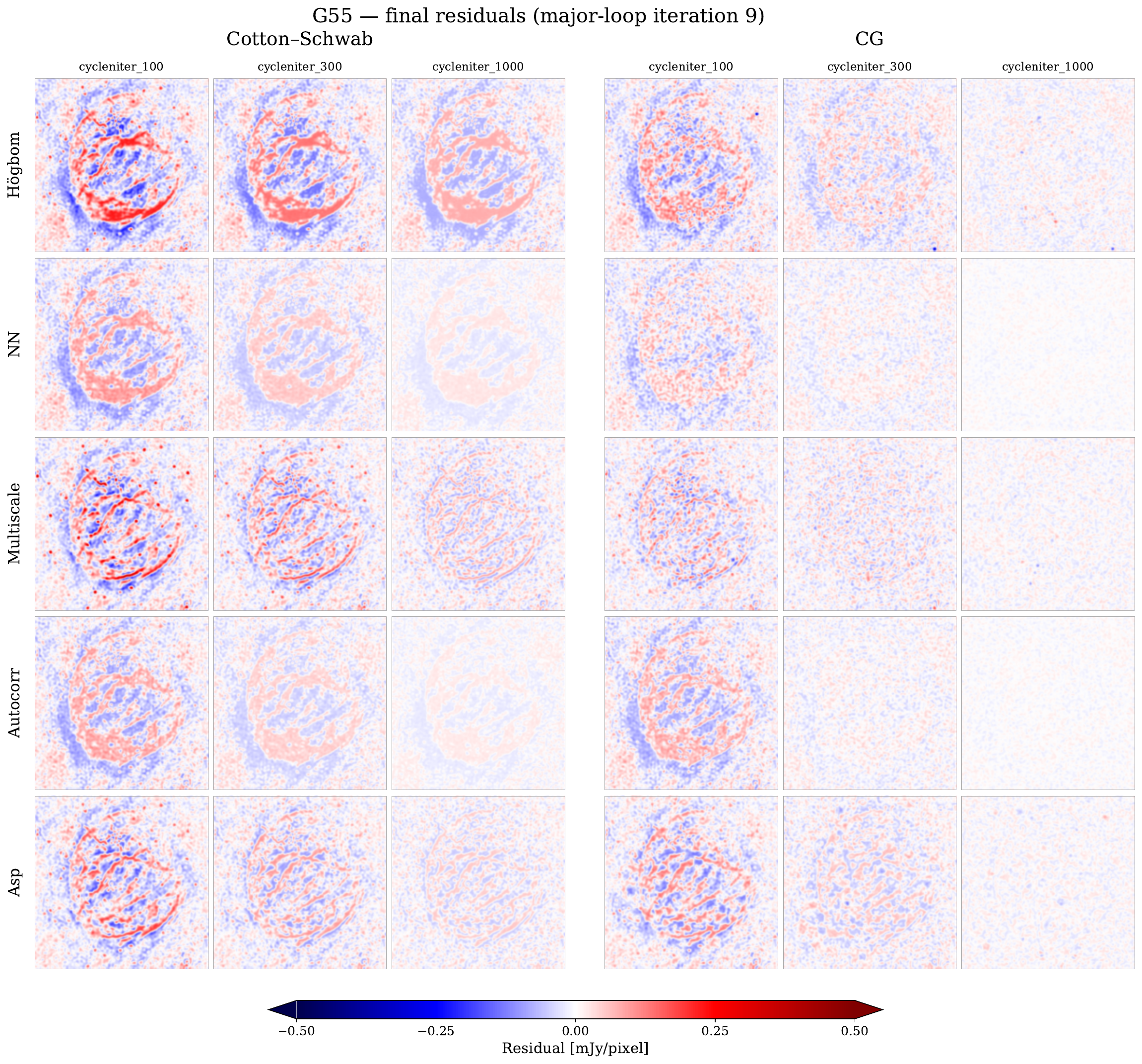}
    \caption{Final residual maps of G055.7+3.4 at recorded major-loop iteration 9 for the three stopping configurations. Rows show H\"ogbom, NN, Multiscale, Autocorr, and Asp, from top to bottom. The left three columns use Cotton--Schwab and the right three CG; each block shows \texttt{cycleniter\_100}, \texttt{cycleniter\_300}, and \texttt{cycleniter\_1000}, from left to right. All 30 panels share the field of view, sampling, and fixed linear colour scale of the corresponding residual-sequence plots. Values outside the displayed range are saturated.}
    \label{fig:g55_stopping_residuals}
\end{figure*}

\begin{figure*}[tp]
    \centering
    \includegraphics[width=\textwidth,height=0.82\textheight,keepaspectratio]{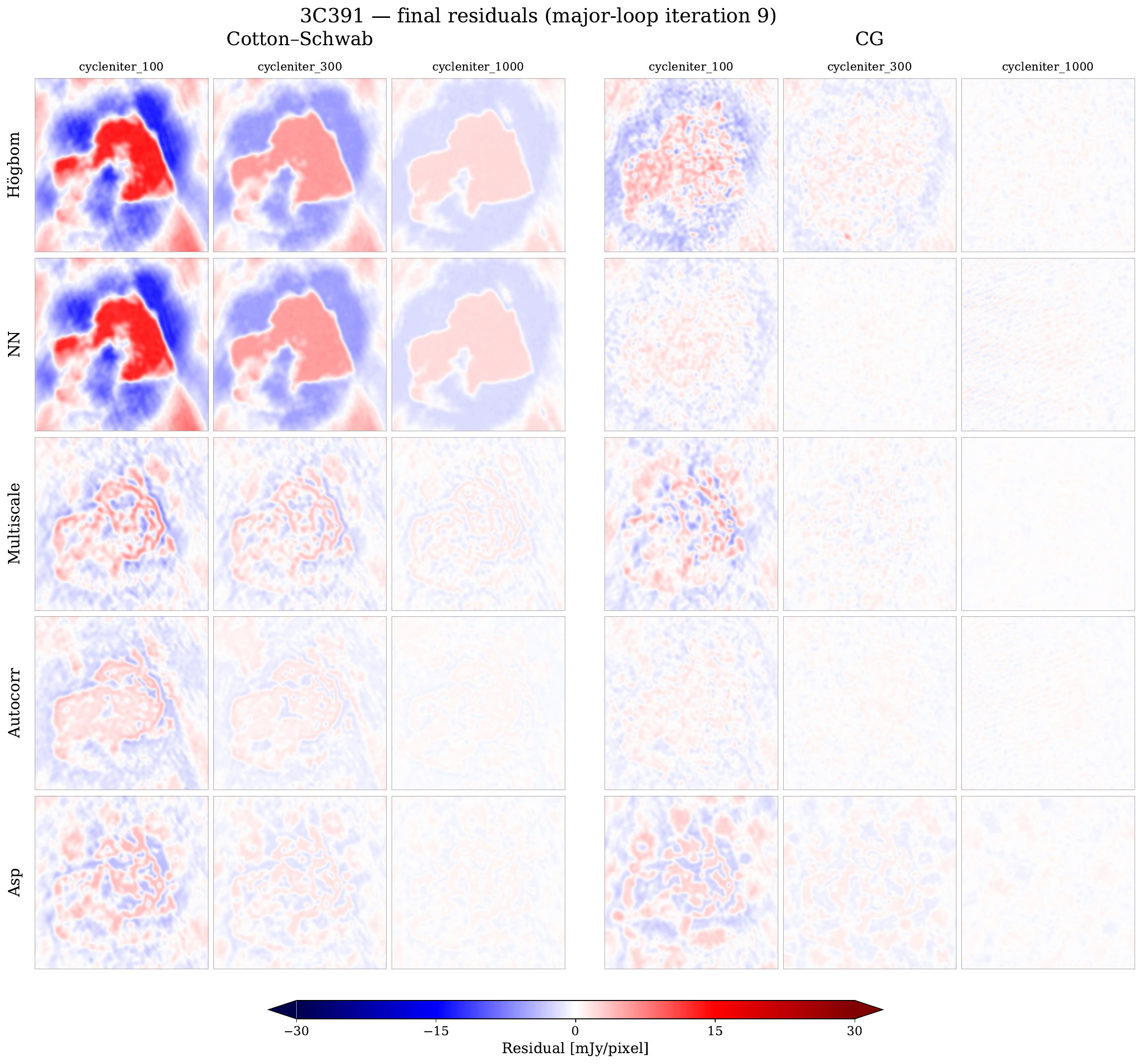}
    \caption{Final residual maps of 3C391 at recorded major-loop iteration 9 for the three stopping configurations. Rows show H\"ogbom, NN, Multiscale, Autocorr, and Asp, from top to bottom. The left three columns use Cotton--Schwab and the right three CG; each block shows \texttt{cycleniter\_100}, \texttt{cycleniter\_300}, and \texttt{cycleniter\_1000}, from left to right. All 30 panels share the field of view, sampling, and fixed linear colour scale of the corresponding residual-sequence plots. Values outside the displayed range are saturated.}
    \label{fig:3c391_stopping_residuals}
\end{figure*}

The final residual maps in Figs.~\ref{fig:cyga_stopping_residuals}--\ref{fig:3c391_stopping_residuals} broaden the comparison to all three VLA datasets. Moving from \texttt{cycleniter\_100} to deeper minor-loop configurations generally suppresses persistent residual structure in G055.7+3.4 and 3C391 as well as in Cygnus~A. The same broad tendencies with respect to the major- and minor-loop schemes remain visible, while differences between already effective combinations become smaller. This is consistent with earlier saturation when each minor loop is allowed to make more progress. The benefit is not strictly monotonic for every combination: for example, the final residual norm for Asp on Cygnus~A and for NN+CG on 3C391 does not improve from \texttt{cycleniter\_300} to \texttt{cycleniter\_1000}. Such exceptions do not overturn the overall trend, but show that deeper deconvolution is not automatically a better strategy.

The ideal algorithm combination therefore cannot be selected independently of its stopping criteria and control parameters. A combination that appears less effective under a short minor-loop budget may approach the performance of another when allowed to deconvolve more deeply, while a method that already approaches saturation may gain little from additional work. Selecting a practical configuration requires balancing residual structure, reconstruction quality, convergence per major-loop update, and computational cost. A systematic optimization over algorithms, stopping rules, and their parameters is a multiobjective problem beyond the scope of this benchmark. Here, the three configurations demonstrate the importance of that joint choice; the following subsection examines its computational consequences.

\subsection{Computational cost and practical implications}
\label{sec:computational_cost}

\begin{figure*}[tp]
    \centering
    \includegraphics[width=\textwidth]{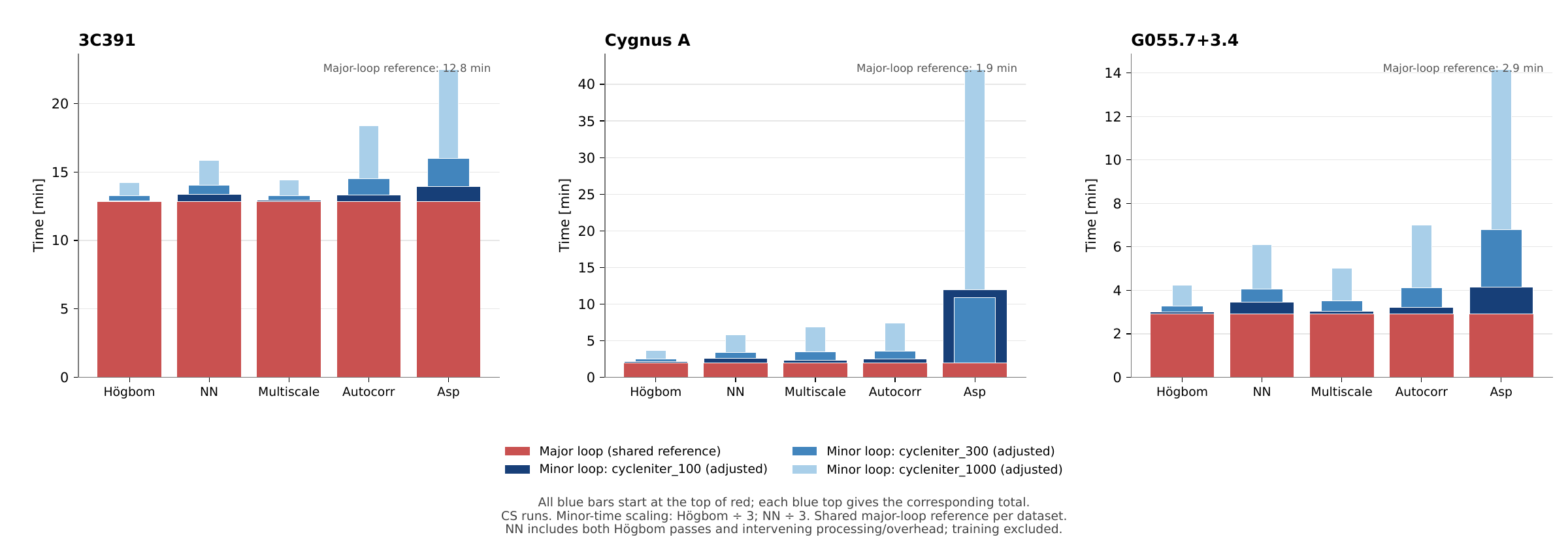}
    \caption{Adjusted timing comparison for Cotton--Schwab major-loop updates. Panels show 3C391, Cygnus~A, and G055.7+3.4. Red bars give the shared major-loop reference from the corresponding H\"ogbom \texttt{cycleniter\_100} run. Dark, medium, and light blue show the minor-loop contributions for \texttt{cycleniter\_100}, \texttt{cycleniter\_300}, and \texttt{cycleniter\_1000}; each begins at the top of red. The NN contribution includes both H\"ogbom passes, their local setup, the intervening network application, data transfers, and inter-call overhead. Values are standardized estimates over the evaluation timing window, not complete elapsed runtimes; network training is excluded.}
    \label{fig:timing_cs}
\end{figure*}

\begin{figure*}[tp]
    \centering
    \includegraphics[width=\textwidth]{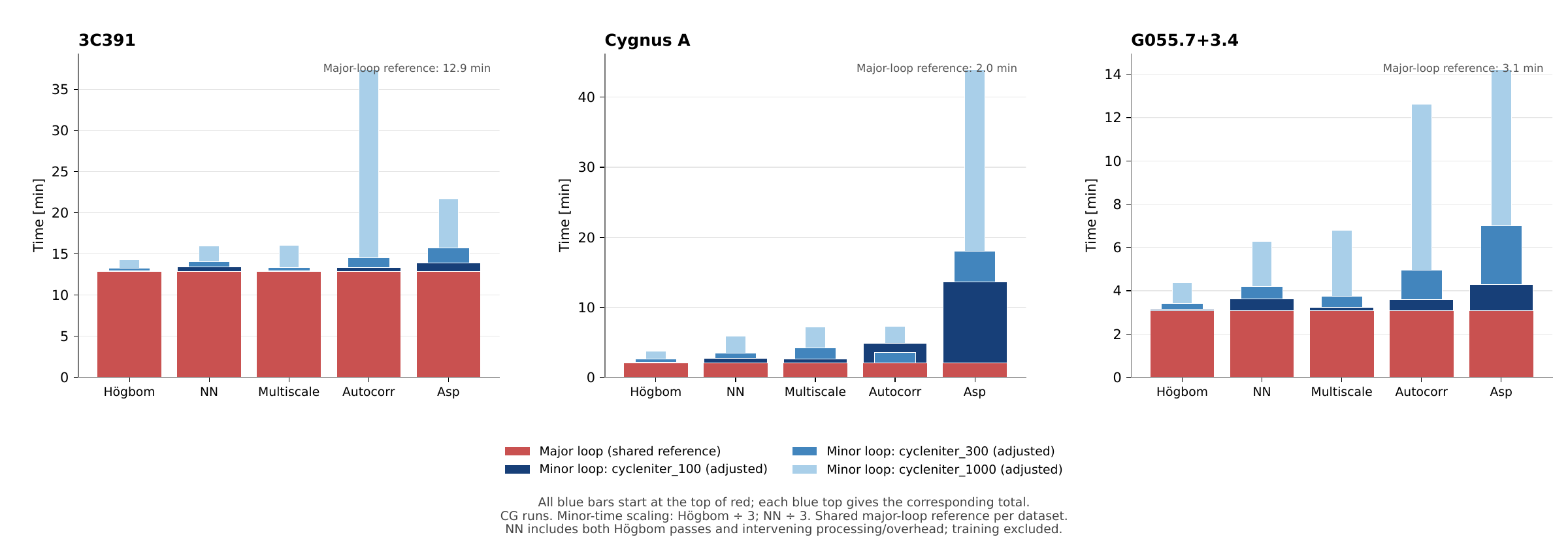}
    \caption{Adjusted timing comparison for CG major-loop updates. Panels show 3C391, Cygnus~A, and G055.7+3.4. Red bars give the shared major-loop reference from the corresponding H\"ogbom \texttt{cycleniter\_100} run. Dark, medium, and light blue show the minor-loop contributions for \texttt{cycleniter\_100}, \texttt{cycleniter\_300}, and \texttt{cycleniter\_1000}; each begins at the top of red. The NN contribution includes both H\"ogbom passes, their local setup, the intervening network application, data transfers, and inter-call overhead. Values are standardized estimates over the evaluation timing window, not complete elapsed runtimes; network training is excluded.}
    \label{fig:timing_cg}
\end{figure*}

We now consider computational cost alongside convergence as a function of major-loop iteration. Figures~\ref{fig:timing_cs} and~\ref{fig:timing_cg} compare the \texttt{cycleniter\_100}, \texttt{cycleniter\_300}, and \texttt{cycleniter\_1000} configurations for the three VLA datasets, using CS and CG, respectively. The red contribution is the major-loop reference. Each blue bar starts at the top of this reference, so its upper edge gives the corresponding total estimate. First, we note that, as expected, that a change from the CS to the CG heuristics does not materially change the major-loop cost.

Second, the additional progress obtained by deconvolving more deeply can come at a substantial computational cost. This is apparent both when more minor-loop iterations are allowed and when individual updates involve more elaborate operations, particularly the component fitting in Asp and cluster construction in Autocorr (Table~\ref{tab:minor_loop_comparison}). In contrast, Multiscale generally remains closer to the inexpensive H\"ogbom and NN minor-loop contributions, especially with a moderate stopping budget. Where the shared major-loop contribution dominates, these differences have a relatively small effect on the total estimate. With deeper minor-loop sequences, however, the deconvolution cost can become comparable to or exceed that reference. The cost hierarchy is not universal (Autocorr can also be competitive in some configurations), but increasingly elaborate or prolonged deconvolution does not provide its additional convergence for free.

Minor-loop timing need not increase with the iteration ceiling. Asp-CLEAN has additional stopping rules (e.g. negative largest-scale fits or L-BFGS-B difficulties) and can switch to H\"ogbom updates when fitted components repeatedly collapse to point sources \citep{Bhatnagar2004,Hsieh2021,Hsieh2026}. Deeper early cleaning can trigger this switch earlier in later cycles, reducing their cost. Autocorr costs likewise depend on the evolving residual and cluster construction, rather than the iteration ceiling alone.

Combined with Sects.~\ref{sec:observed_convergence} and~\ref{sec:stopping_dependence}, these results suggest a practical balance: a relatively inexpensive multiscale minor loop, allowed to deconvolve moderately deeply, coupled with CG. This combination often approaches the residual quality of the best-performing alternatives while avoiding the largest minor-loop costs. Cygnus~A illustrates the trade-off: Multiscale+CG in \texttt{cycleniter\_300} reaches a final residual norm close to that of Asp+CS in the same configuration, with an adjusted total estimate of approximately 4.2 minutes rather than 10.9 minutes. The purpose of this comparison is not to identify a universal optimum, but to show that effective major-loop acceleration can reduce the need for a more expensive minor-loop update.

A more sophisticated minor loop combined with CS provides another route to a similarly effective reconstruction, but may require substantially more computation, particularly for Asp, while CG heuristics offer the same level of improvement with no additional cost. Conversely, once an effective minor-loop method already approaches the attainable residual level with CS, replacing CS by CG need not produce a commensurate further gain, as shown in Sects.~\ref{sec:synthetic_consistency}, \ref{sec:observed_convergence}, and~\ref{sec:stopping_dependence}. The saturation discussed above therefore has a computational consequence: combining the most elaborate choices in both loops does not necessarily give the best balance between reconstruction progress and cost. This does not remove the advantages of Autocorr or Asp in individual cases; it argues for assessing their additional work against the improvement already obtained by the major loop heuristics.

The evidence consequently favours moderately deep Multiscale+CG as a promising practical configuration for these VLA examples, rather than simply maximizing minor-loop depth or complexity. A definitive runtime optimum would require complete elapsed timings and comparison at a common reconstruction or residual target, together with the parameter exploration discussed in Sect.~\ref{sec:stopping_dependence}. We next examine whether the same convergence and cost considerations carry over to other data regimes.

\subsection{Outlook: other data regimes and imaging modes}
\label{sec:vlbi_regime}

VLBI provides a different data regime from the VLA observations that dominate this benchmark. Its sparse and often strongly anisotropic Fourier sampling, different range of accessible angular scales, and calibration limitations change both the reconstruction problem and the balance of computational costs. The MOJAVE example therefore serves as an outlook on the applicability of the preceding findings, rather than an exhaustive validation for VLBI.

\begin{figure*}[tp]
    \centering
    \includegraphics[width=\textwidth,height=0.82\textheight,keepaspectratio]{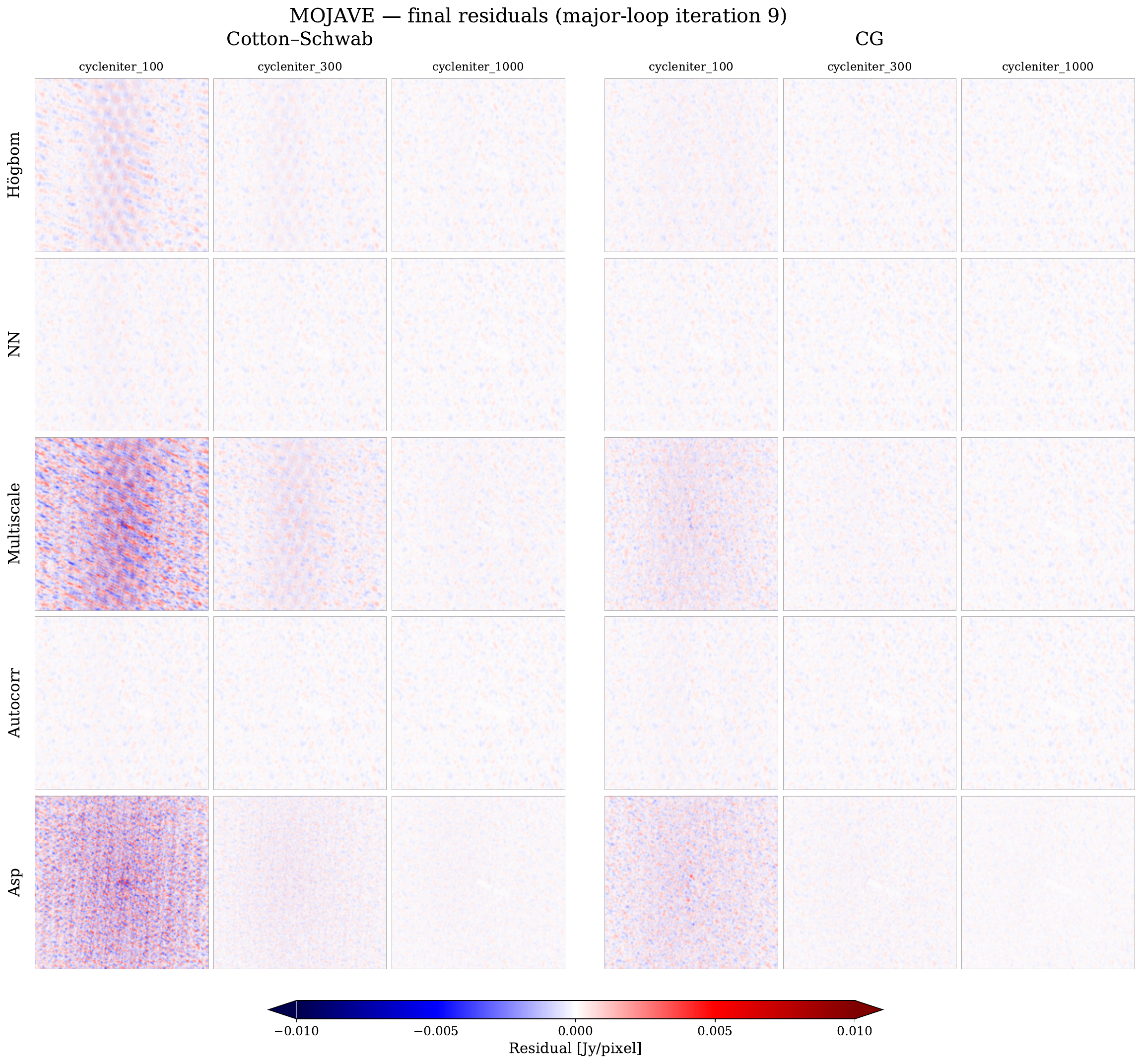}
    \caption{Final residual maps for the MOJAVE dataset at recorded major-loop iteration 9. Rows show H\"ogbom, NN, Multiscale, Autocorr, and Asp, from top to bottom. The left three columns use Cotton--Schwab and the right three CG; each block shows \texttt{cycleniter\_100}, \texttt{cycleniter\_300}, and \texttt{cycleniter\_1000}, from left to right. All panels use the same $0.1\arcsec$ field, sampled on a $1025\times1025$ grid, and a fixed linear colour scale spanning $\pm0.01$\,Jy per pixel. Values outside this range are saturated.}
    \label{fig:mojave_stopping_residuals}
\end{figure*}

\begin{figure*}[tp]
    \centering
    \includegraphics[width=\textwidth]{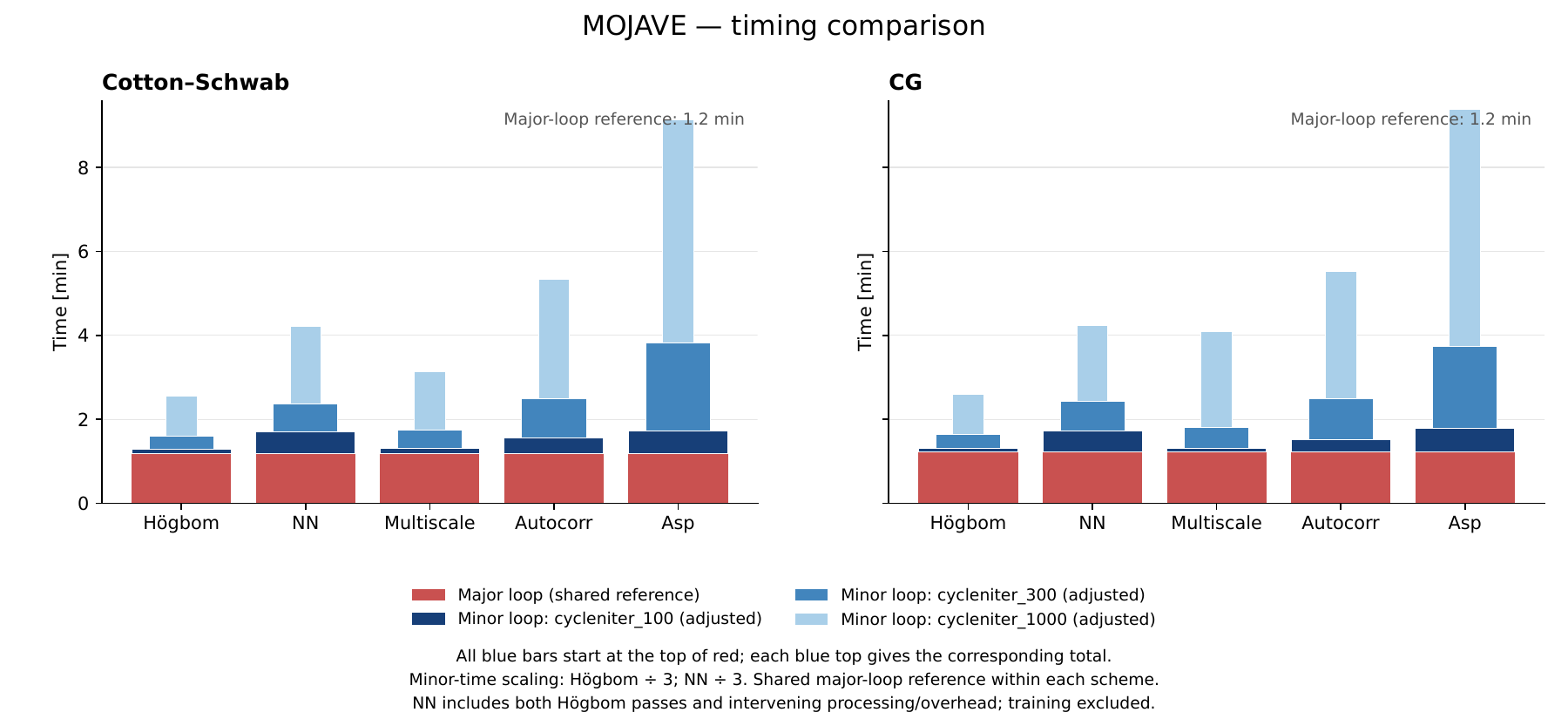}
    \caption{Adjusted timing comparison for the MOJAVE dataset, with Cotton--Schwab on the left and CG on the right. The two panels share a time axis. Red bars show the shared major-loop reference from the matching H\"ogbom \texttt{cycleniter\_100} run. Dark, medium, and light blue represent the minor-loop contributions for \texttt{cycleniter\_100}, \texttt{cycleniter\_300}, and \texttt{cycleniter\_1000}; each starts at the top of red. As in Sect.~\ref{sec:computational_cost}, the NN contribution includes both H\"ogbom passes, their local setup, the intervening network application, data transfers, and inter-call overhead. The standardized estimates exclude network training and do not represent complete elapsed runtimes.}
    \label{fig:mojave_timing}
\end{figure*}

The final residuals in Fig.~\ref{fig:mojave_stopping_residuals} show broadly similar benefits from CG and deeper minor-loop deconvolution, but the relative performance of the minor-loop methods changes. In particular, Multiscale and Asp leave more pronounced residual structure in \texttt{cycleniter\_100}, especially with CS, than in the VLA comparisons. Deeper deconvolution substantially reduces this difference, although the timing estimates in Fig.~\ref{fig:mojave_timing} show the associated cost. Thus, the preference for a particular combination does not transfer unchanged between observational regimes. The weaker performance of conventional multiscale variants here is not entirely unexpected given their more limited adoption in VLBI, where point-component CLEAN remains common and scale-dependent imaging requires care in handling gaps in the Fourier coverage \citep{Mueller2023a}. However, this example does not imply a general limitation of multiscale representations for VLBI, as demonstrated by the strong performance of Autocorr. Instead, it motivates further testing of scale choices, stopping rules, and their interaction with the major-loop scheme for VLBI cases.

Other important extensions are spectral-line cube imaging and wideband continuum imaging. Although some of the present datasets span a finite bandwidth, our single-intensity-term reconstructions do not constitute a full test of these modes. We have not compared all five minor-loop algorithms across them: the Autocorr and NN implementations used in this study do not currently provide the required integrated support, and wideband Asp has not been fully tested within this benchmark. This is a limitation of the present comparison, rather than an absence of wideband Asp developments; the WAsp formulation and its validation are described by \citet{Hsieh2026}. The algorithm of choice is \texttt{mtmfs}, which can be understood as a spectral variant of point-source H\"ogbom CLEAN \citep{Rau2011}. Hence, we use a single minor-loop strategy and test only the major-loop strategies in this regime.

\begin{figure*}[tp]
    \centering
    \includegraphics[width=\textwidth,height=0.82\textheight,keepaspectratio]{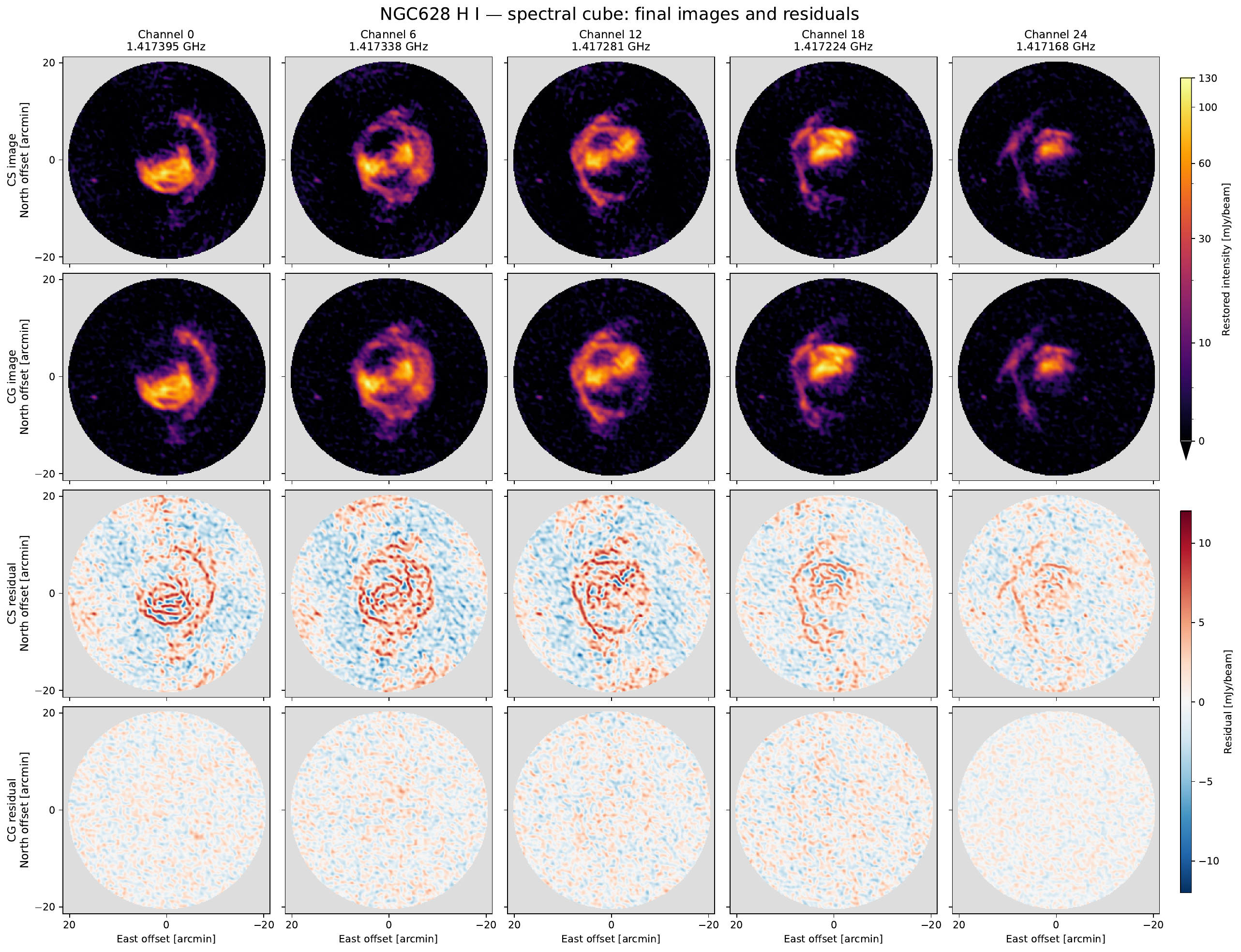}
    \caption{Final NGC628 H\,\textsc{i} cube comparison. Columns show zero-based channels 0, 6, 12, 18, and 24, spanning the strongest line emission in the reconstructed cube; their frequencies are indicated above. Rows show CS restored images, CG restored images, CS residuals, and CG residuals. Each panel covers approximately $42.7'$ on a side. The restored images share an asinh intensity scale and the residuals share a linear scale of $\pm12\,\mathrm{mJy\,beam^{-1}}$. Grey denotes masked pixels.}
    \label{fig:cube_cs_cg}
\end{figure*}

\begin{figure*}[tp]
    \centering
    \includegraphics[width=\textwidth,height=0.82\textheight,keepaspectratio]{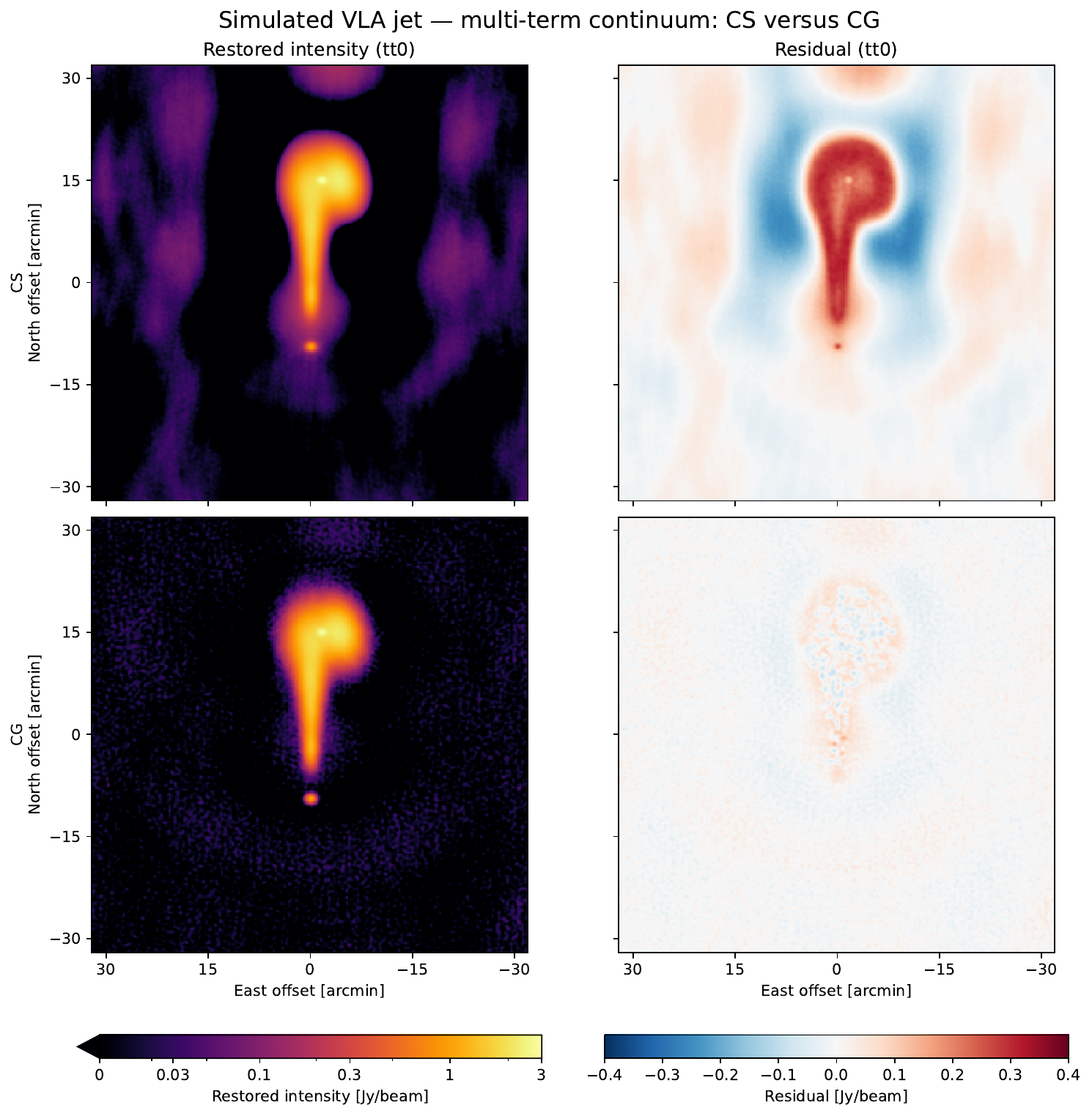}
    \caption{Final multi-term continuum reconstruction of the simulated VLA jet. CS is shown above and CG below; restored intensity is shown on the left and residuals on the right. All panels display the zeroth Taylor term over a $64'$ field. The restored images share an asinh intensity scale and residuals share a linear scale of $\pm0.4\,\mathrm{Jy\,beam^{-1}}$. The matched colour scales reveal the reduction in extended residual structure with CG.}
    \label{fig:wideband_cs_cg}
\end{figure*}

\begin{figure*}[tp]
    \centering
    \includegraphics[width=\textwidth,height=0.82\textheight,keepaspectratio]{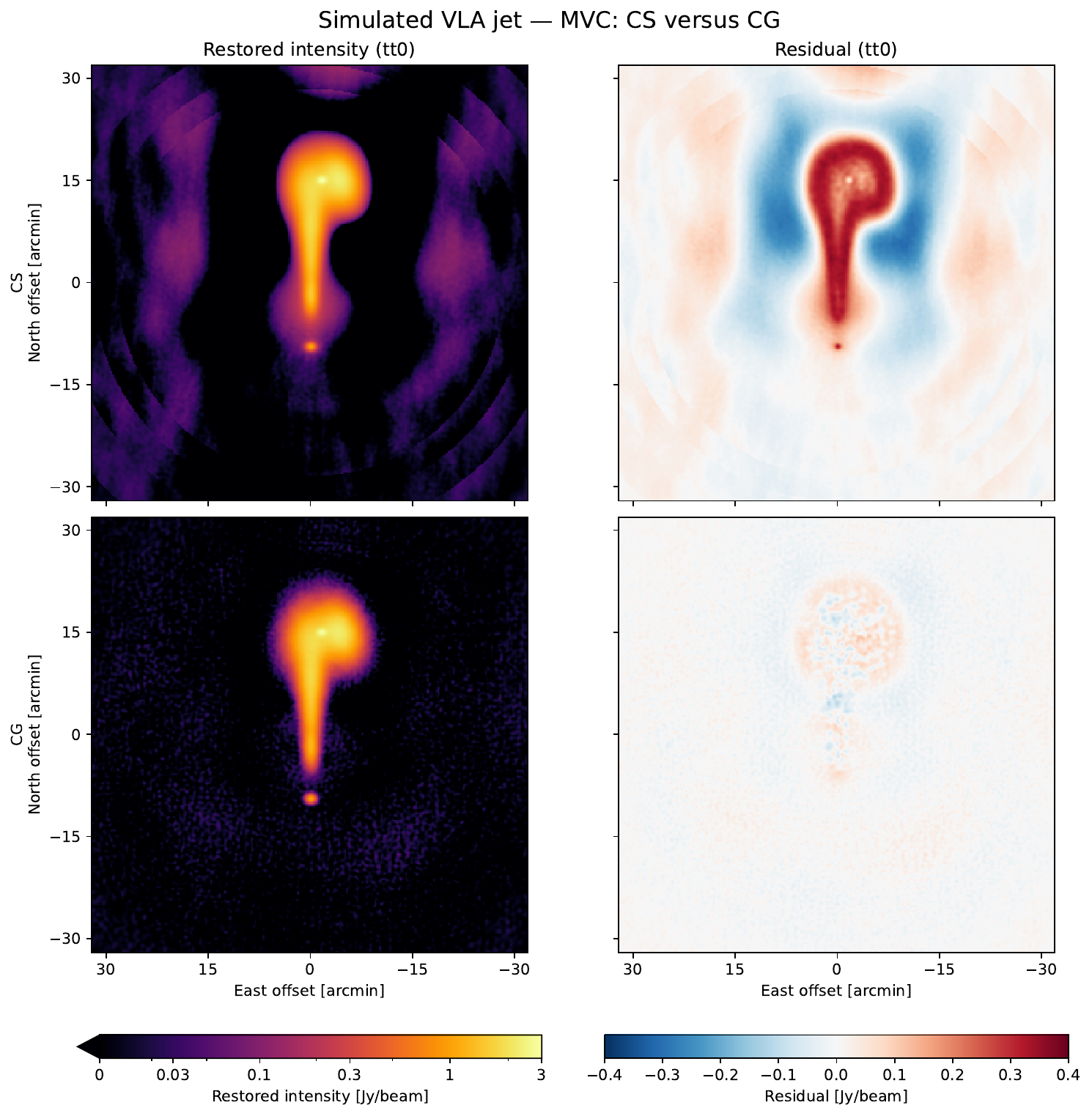}
    \caption{Final MVC reconstruction of the same simulated VLA jet, using the layout, field of view, and colour scales of Fig.~\ref{fig:wideband_cs_cg}. The zeroth Taylor-term restored images and residuals again show reduced extended artefacts and residual structure with CG.}
    \label{fig:mvc_cs_cg}
\end{figure*}

The supplementary comparisons in Figs.~\ref{fig:cube_cs_cg}--\ref{fig:mvc_cs_cg} illustrate these extensions using the datasets and settings described in Sect.~\ref{sec:test_data}. In the NGC628 spectral cube, CS and CG recover similar large-scale line-emission morphology, while CG leaves substantially less coherent residual structure in the five displayed channels. This is consistent with the benefits of major-loop acceleration found in the continuum benchmark and in the spectral-cube tests of \citet{Mueller2026}.

The simulated jet shows a similar trend in both multi-term continuum and MVC imaging. The main jet morphology is recognizable with either major-loop scheme, but CG reduces the broad residual emission associated with the source and the surrounding sidelobe structure. The corresponding restored images also show fewer extended artefacts. Agreement between these two examples supports the applicability of the accelerated update to imaging with a spectral model.

The major-loop update strategy is, in principle, independent of the particular implementation of the measurement operator. It can therefore be combined with different gridders, including A- and AW-projection and their wideband extensions, provided that prediction, residual formation, and the minor-loop approximation consistently describe the adopted response \citep{Bhatnagar2008,Bhatnagar2013}. However, compatibility at this theoretical level does not remove the need to validate numerical behaviour for each imaging mode, especially where direction-dependent responses make the approximate deconvolution operator less representative of the full normal operator.

These extensions may also shift the preferred balance between the two loops and the algorithms considered. Our practical conclusions are based mainly on VLA examples, whereas other telescopes, visibility volumes, image sizes, and spectral configurations can change the relative cost of gridding and deconvolution substantially. If a major-loop update is particularly expensive, spending more time on the minor loop can be worthwhile when it reduces the number of major-loop operations required to reach an acceptable reconstruction. Conversely, when the image-domain work dominates, a more elaborate minor loop may offer little runtime benefit despite requiring fewer major-loop updates. The balance identified in Sect.~\ref{sec:computational_cost} should therefore be reconsidered for every intended telescope and imaging mode.

A first-order cost model can help forecast this balance. For fixed convolution-kernel support and imaging settings, gridding and degridding scale approximately with the number of visibilities, $N_{\rm vis}$, while peak searches and residual updates in a simple minor-loop iteration scale approximately with the number of image pixels, $N_{\rm pix}$. Including the Fourier transforms, a schematic total cost is
\begin{equation}
 \begin{aligned}
 T &\simeq K_{\rm maj}
 \left[c_{\rm grid}N_{\rm vis}
       +c_{\rm FFT}N_{\rm pix}\log N_{\rm pix}\right]
 \\
 &\quad +c_{\rm minor}N_{\rm iter}N_{\rm pix},
 \end{aligned}
 \label{eq:runtime_forecast}
\end{equation}
where $K_{\rm maj}$ is the number of major-loop updates and $N_{\rm iter}$ the total number of minor-loop iterations. The coefficients depend on the implementation and hardware. The visibility count can be written approximately as
\begin{equation}
 N_{\rm vis}\simeq
 \frac{N_{\rm ant}(N_{\rm ant}-1)}{2}\,
 N_t N_\nu N_{\rm corr},
 \label{eq:visibility_count_scaling}
\end{equation}
for an array with $N_{\rm ant}$ antennas, $N_t$ time samples, $N_\nu$ frequency channels, and $N_{\rm corr}$ correlation products, before accounting for flagging and baseline-dependent averaging. For fixed sampling intervals, longer observations and wider bandwidths increase the major-loop work approximately linearly, while increasing the antenna count increases it approximately quadratically. These statements concern data volume; sensitivity also depends on collecting area, system noise, and weighting \citep{Thompson2017}. Parallel execution on GPUs changes this cost estimate according to the parallel efficiency.

The image-domain cost is controlled by the required field of view and angular sampling. For a square field of angular width $\Theta$ and pixel spacing $\Delta\theta$, $N_{\rm pix}\simeq(\Theta/\Delta\theta)^2$. Doubling the field width or halving the pixel spacing therefore quadruples the pixel-dependent work, with an additional logarithmic factor for Fourier transforms. Gridding costs also depend on the convolution support: a direct convolutional gridder with a $J\times J$ kernel requires work proportional to $N_{\rm vis}J^2$. Larger kernels for direction-dependent corrections can thus make major-loop updates more expensive even at fixed visibility count; kernel construction and caching introduce further costs \citep{Bhatnagar2008,Bhatnagar2013}.

Additional model dimensions affect both loops. In a spectral cube, Fourier transforms and image-domain processing are repeated over the reconstructed channels, while their visibility samples are already included in $N_{\rm vis}$ and should not be counted twice. Multi-term continuum imaging instead maintains several coupled coefficient images and PSF cross terms \citep{Rau2011}. In the minor loop, a fixed-scale search typically processes one residual map per scale, while adaptive fitting adds objective and gradient evaluations whose number depends on optimizer convergence. Consequently, neither the number of spectral terms nor algorithmic complexity can be represented by a universal constant overhead. Their effects on runtime and memory must be included when applying Eq.~\ref{eq:runtime_forecast} to a particular imaging mode.

The stopping threshold also influences the required minor-loop work. For an ideal isolated point source, repeatedly subtracting a fixed fraction $g$ (i.e. the minor-loop gain) of its residual peak gives
\begin{equation}
 P_n=P_0(1-g)^n,
 \qquad P_0=1\,{\rm Jy}.
 \label{eq:peak_decay}
\end{equation}
For a threshold $0<\tau<P_0$ in the same peak normalization, the required number of updates is
\begin{equation}
 n_{\min}=\left\lceil
       \frac{\ln(\tau/P_0)}{\ln(1-g)}
       \right\rceil
 \simeq \frac{1}{g}\ln\!\left(\frac{P_0}{\tau}\right),
 \label{eq:threshold_iterations}
\end{equation}
where the approximation assumes small $g$. If $\tau=q\sigma$ for a fixed significance factor $q$, and additional independent visibilities have comparable individual noise and weighting, the thermal image noise decreases approximately as $\sigma\propto N_{\rm vis}^{-1/2}$ \citep{Thompson2017}. Increasing the visibility count by a factor $f$ then increases this idealized update count by approximately $\ln(f)/(2g)$. Merely subdividing the same observing time or bandwidth into more visibility samples does not supply this sensitivity gain. Extended emission, sidelobe coupling, changing peaks, and calibration errors also prevent Eq.~\ref{eq:threshold_iterations} from predicting the full CLEAN iteration count directly. Nevertheless, these scalings explain why data volume, image size, and the requested noise threshold should all enter forecasts of the preferred major- and minor-loop balance. For fixed per-visibility noise, the major-loop cost grows linearly with additional independent samples, whereas the idealized point-source iteration count grows only logarithmically through the lower stopping threshold. Conversely, finer image sampling increases the work of each minor-loop update without necessarily improving sensitivity. Large visibility volumes or expensive direction-dependent gridding can therefore favour a deeper minor loop if it saves major-loop updates, whereas large images, many scales, or costly component fitting can favour inexpensive minor-loop updates combined with major-loop acceleration. The preferred balance should be forecast from these quantities and verified at a common reconstruction target.

\section{Conclusions}
\label{sec:conclusions}

We have compared five minor-loop methods (H\"ogbom, a novel NN-assisted variant, Multiscale, Autocorr, and Asp-CLEAN) combined with Cotton--Schwab and conjugate-gradient major-loop strategies. By varying both algorithm choices and the minor-loop iteration budget, we examine the interaction between component representation, major-loop acceleration, and deconvolution depth. Our initial focus on the CLEAN framework is intentional: it offers practical improvements that can build on mature observatory software and be deployed on short timescales. The comparison also establishes a competitive baseline for subsequent studies of alternative imaging approaches.

The selected minor-loop methods provide straightforward extensions of the CLEAN framework with different degrees of flexibility in their component representations. H\"ogbom uses point components, Multiscale selects templates from a fixed set of scales, Autocorr constructs adaptive component clusters, and Asp optimizes component parameters. Greater flexibility can represent extended emission more efficiently, but generally requires additional computation to construct, select, or optimize each template. The new NN-assisted method learns to transform a H\"ogbom component model into a multiscalar representation, using spatial patterns already encoded in the point components. H\"ogbom passes before and after the network transformation retain the familiar deconvolution workflow and refine the proposed model.

We compare the ten algorithm combinations under three minor-loop iteration ceilings on three observed VLA datasets, giving 30 reconstructions per dataset. A synthetic dataset with known ground truth provides a consistency check, while additional examples explore VLBI, spectral-line, and wideband continuum imaging; the VLA benchmark also includes a mosaic. All tested combinations remained stable and converged to reasonable source structures, supporting their robustness within the scope of this benchmark. In the synthetic experiment, all ten combinations recover essentially the same source morphology and approach the known sky, while their convergence rates, measured by the residual and the difference from the ground truth, differ. The observed VLA datasets broadly confirm this distinction: their final reconstructions show similar principal structures, but the number of major-loop updates needed to remove coherent residual emission depends strongly on the algorithm combination.

The major- and minor-loop choices must therefore be assessed together. CG often substantially improves convergence per major-loop update compared with CS. More effective component representations and deeper minor-loop deconvolution provide a complementary route to improvement by cleaning more structure in every minor cycle, but the benefits of changing both loops are not necessarily additive. Our tests highlight a saturation regime: once an algorithm combination reaches the attainable noise or residual floor, with little remaining coherent source structure in the residual, additional sophistication need not change the reconstruction endpoint. Further residual reduction at this stage may fit noise rather than improve the recovered source structure. The main benefit may instead lie in the first few major-loop iterations, by approaching the same endpoint more rapidly.

For the VLA examples studied here, moderately deep Multiscale CLEAN combined with CG offers a promising balance between convergence and computational cost. It often approaches the residual quality of the best-performing combinations while retaining relatively inexpensive minor-loop updates. Autocorr frequently ranks among the best minor-loop methods for convergence, especially with CS, and residual reduction, demonstrating the effectiveness of its adaptive component clusters, although it is generally more expensive than Multiscale. Asp also performs well in most cases, but its additional fitting cost does not always yield further improvement once the reconstruction approaches saturation. This is particularly apparent with CG, where simpler minor-loop methods can already achieve similar convergence. More elaborate minor-loop deconvolution with CS offers another route to comparable results, sometimes at substantially greater cost. NN assistance provides a relatively inexpensive alternative to explicit multiscale searches and can approach the reconstruction quality of more costly multiscalar methods, although its advantage is not yet consistent across all examples.

The preferred balance does not transfer unchanged to every observing regime, even when the broad trends persist. In the VLBI example, conventional Multiscale and Asp updates are less consistently effective than in the VLA cases, consistent with their more limited adoption in the VLBI community. CG nevertheless generally improves on CS, and Autocorr remains more effective than standard H\"ogbom. The supplementary spectral-cube, multi-term continuum, and MVC examples support the applicability of CG beyond single-image continuum reconstruction, without constituting a full comparison of minor-loop methods in those modes.

Telescope sampling, image dimensions, spectral representation, and direction-dependent gridding alter the relative computational cost of the two loops. Larger visibility volumes can favour additional minor-loop work if it avoids expensive major-loop updates, while costly image-domain processing can favour simpler updates coupled with major-loop acceleration. We provide simple estimates for extrapolating computational costs to other instruments in terms of pixel count, visibility count, and the required dynamic range. These estimates can help anticipate how the balance may shift, but cannot replace a detailed assessment of the algorithm combinations and pipeline settings appropriate to each array.

The broader lesson is that improvements to either loop in isolation do not establish the performance of the combined imaging algorithm. The practical objective is to reach an attainable reconstruction quality at the lowest computational cost, allocating work between the loops according to the data regime. In our tests, major-loop acceleration provides the strongest improvement for little additional cost, while a moderately flexible minor-loop representation captures much of the remaining benefit. Relatively simple changes within CLEAN can already deliver convergence in a fraction of the major-loop iterations, residuals smaller by factors of a few at the same iteration count, and reconstruction errors smaller by factors of a few when compared with a known sky, depending on the dataset and stage of convergence. These improvements are therefore fully achievable within the existing CLEAN framework. This sets a more demanding baseline for new imaging methods beyond the CLEAN framework, including approaches based on machine learning: they should be compared with effective modern CLEAN combinations, rather than plain H\"ogbom alone. For scalable imaging, the aim should be to improve on the reconstruction quality of these modern CLEAN baselines while reaching a common quality target faster than H\"ogbom, especially when the proposed method uses more expensive computational steps. We emphasize that we do not argue that CLEAN-based methods will or should remain the standard in radio interferometry. In fact, given the impressive improvements claimed recently by neural-network-based imaging techniques, it would be surprising if CLEAN were to remain the sole standard. However, we argue that the CLEAN framework, despite its fifty-year development history, has not yet reached its performance ceiling, and that the standard against which more modern, well-performing but less established methods are assessed should be correspondingly higher.

Future work will extend this benchmark to additional telescopes and imaging modes, measure complete runtimes at matched reconstruction quality, and evaluate alternative imaging frameworks against the baseline established here. The present results identify the joint choice of major-loop strategy, minor-loop representation, and stopping rule as central to scalable imaging. Computationally inexpensive multiscalar extensions of CLEAN, coupled with effective major-loop updates, therefore offer a promising direction for future imaging pipelines.

Returning to the motivation of this work, improvements by factors of a few in convergence per major-loop iteration, residual level, and reconstruction accuracy against a known sky are already accessible within CLEAN, depending on the dataset and stage of convergence. Such gains need not require a substantial increase in computational cost, particularly through CG updates and, in favourable cases, Autocorr or NN-assisted minor loops. H\"ogbom, Multiscale, and Asp-CLEAN, together with an implementation of CG major-loop updates, are already available in CASA \citep{CASA2022}, connecting this benchmark directly to existing observatory software. The strong performance of Autocorr-CLEAN also motivates its planned inclusion in CASA.

\clearpage

\begin{acknowledgments}
This work made use of CASA 6.7.6 \citep{CASA2022} and LibRA\footnote{\url{https://github.com/ARDG-NRAO/LibRA}} software packages. We thank the LibRA team for their infrastructure support.

H.M. acknowledges support for this work through the NRAO Jansky Fellowship. K.F. acknowledges support through the NRAO Summer Student Research Program.

The National Radio Astronomy Observatory is a facility of the U.S. National Science Foundation operated under cooperative agreement by Associated Universities, Inc.

OpenAI Codex was used to assist with LaTeX formatting and manuscript preparation.

\end{acknowledgments}

\bibliographystyle{aasjournalv7.1}
\bibliography{lib}

\end{document}